\documentclass[11pt]{article}

\usepackage[margin=1.1in]{geometry}
\usepackage{latexsym}
\usepackage{amsmath,amssymb,amsfonts,amsthm,mathtools}
\usepackage{xcolor}
\usepackage[authoryear,round]{natbib}
\usepackage{graphicx,booktabs,array,tabularx}
\usepackage{placeins,flafter}
\usepackage{float}
\usepackage{parskip}
\usepackage{enumitem,bm,titlesec,fancyhdr,microtype}
\usepackage{tikz,pgfplots}
\usetikzlibrary{arrows.meta,positioning,fit,backgrounds}
\pgfplotsset{compat=1.18}
\usepackage{hyperref}
\usepackage{cleveref}
\crefname{appendix}{Appendix}{Appendices}
\Crefname{appendix}{Appendix}{Appendices}

\newtheorem{theorem}{Theorem}
\newtheorem{proposition}{Proposition}
\newtheorem{corollary}{Corollary}
\newtheorem{lemma}{Lemma}

\theoremstyle{remark}
\newtheorem{remark}{Remark}

\hypersetup{
  pdftitle={Robust Selection under Partially Identified Label Shift},
  pdfauthor={Seungjin Choi},
  colorlinks=true,
  linkcolor=blue!70!black,
  citecolor=blue!50!black,
  urlcolor=blue!60!black
}

\newcommand{\R}{\mathbb R}
\providecommand{\E}{\mathbb{E}}
\providecommand{\Prob}{\mathbb{P}}

\newcommand{\Ncal}{\mathcal N}
\newcommand{\Kcal}{\mathcal K}
\newcommand{\Acal}{\mathcal A}

\newcommand{\FDR}{\operatorname{FDR}}
\newcommand{\FDP}{\operatorname{FDP}}
\newcommand{\pFDR}{\operatorname{pFDR}}
\newcommand{\Yield}{\operatorname{Yield}}
\newcommand{\fdp}{\operatorname{fdp}}
\newcommand{\yield}{\operatorname{yield}}

\newcommand{\diag}{\operatorname{diag}}

\newcommand{\ind}{\mathbb I}

\titleformat{\section}{\large\bfseries\color{blue!60!black}}{{\thesection}}{1em}{}[\titlerule]
\titleformat{\subsection}{\normalsize\bfseries\color{blue!40!black}}{{\thesubsection}}{1em}{}
\titleformat{\subsubsection}{\normalsize\itshape\bfseries}{{\thesubsubsection}}{1em}{}

\begin{document}

\begin{center}
  {\LARGE\bfseries\textsf{Robust Selection under Partially Identified Label Shift}}\\[2em]
  {\large Seungjin Choi}\\[1em]
  {\normalsize CROID Research and aSSIST University, Korea}
\end{center}

\vspace{0.5em}
\noindent\rule{\linewidth}{1.5pt}
\vspace{0.5em}

\begin{abstract}
Selecting candidates with false discovery rate (FDR) control becomes
difficult when the population being screened differs from the labeled source
population. Under label shift, class proportions may change while feature
distributions within each class stay fixed. When features are summarized by
a fixed partition into cells, such as prediction-score bins, several class
mixtures may produce the same test cell frequencies but different non-target
probabilities within cells. The test mixture is then only partially
identified. We seek robustness to this ambiguity by bounding the expected
false discovery proportion (FDP), conditional on the observed cell indices
and nonempty selected set, under every compatible mixture. This guarantee
holds for each nonempty output, rather than only on average, and implies
both FDR and positive FDR (pFDR) control. Separate protection combines each
cell's worst case, although these may not occur together. We introduce
shared protection, which averages the selected candidates' non-target
probabilities under each compatible mixture and requires every average to
meet the error bound. Using a test batch's cell counts, the rule chooses how
many candidates to select from each cell, possibly at random. With
class-conditional cell distributions and test cell frequencies known, a
linear program (LP) assigns probabilities to valid selections to maximize
guaranteed yield, the worst-case expected number of true discoveries per
candidate. Shared protection can select with probability approaching one as
batches grow, even when separate protection permits no nonempty selection
with this guarantee. A smaller LP bounds yield at every batch size and gives
its exact large-batch limit above the limiting error threshold, quantifying
the loss from separate protection.
\end{abstract}

\section{Introduction}
\label{sec:intro}

Selecting candidates whose outcomes meet a specified criterion is
common in screening. Examples include identifying defective products,
flagging fraudulent transactions, and finding compounds with a desired
property. We call candidates that meet the criterion \emph{targets}
and the others \emph{non-targets}. A false discovery is a selected
non-target. The false discovery proportion (FDP) is the fraction of
selected candidates that are non-targets, defined as zero when nothing
is selected. The false discovery rate (FDR) is the expected FDP over
the sampling of a test batch, including candidates' features and
target statuses, and any randomization in the selection rule, with
the test population held fixed \citep{BenjaminiY95jrsssb}.

We have labeled observations from a \emph{source population} and
unlabeled candidates from a \emph{test population}. Under \emph{label
shift}, response-class proportions may change while the feature
distribution within each class stays fixed. The classes can be finer
than the target/non-target distinction. For example, if the targets
are products with major functional defects, both defect-free products
and products with minor cosmetic defects are non-targets. A change
in the relative proportions of these two non-target classes can
change the score distribution among non-targets, even though each
class's feature distribution stays fixed. Error estimates based on
source non-targets can then be misleading in the test population.

We summarize features by a fixed partition into \emph{cells}, such
as intervals of a prediction score. The rule uses cell membership
without distinguishing exact scores within a cell. Throughout this
paper, we treat the class-conditional cell distributions and test
cell probabilities as known. Even with this information, the test
class proportions may not be uniquely determined
\citep{LiptonZ2018icml,GargS2020neurips}. Several mixtures may reproduce
the same test cell probabilities while implying different non-target
probabilities within cells. We call these mixtures \emph{compatible}.
The test mixture is then \emph{partially identified}
\citep{TamerE2010are}. This ambiguity is relative to the chosen
partition, which may discard information in the original features.

We require an error bound that holds under every compatible mixture
and remains valid after the batch's cell indices and selected set
are observed. Specifically, for each such observation with a nonempty
selection, the conditional expected FDP must be at most a specified
level $0\le\alpha<1$ (\Cref{sec:selection-objective}). The expectation
is over the unknown target statuses. The realized FDP can exceed
$\alpha$ even when this expectation is bounded. The conditioning is
on the fixed cell representation and selected set, not on the
original full feature vectors.

FDR, by contrast, averages over batches and selections. Positive
FDR (pFDR) averages only over nonempty outputs, when these have
positive probability. Both averages can conceal larger conditional
expected errors. For example, suppose a rule always selects and two
equally likely cell configurations give conditional expected FDPs
of $0$ and $0.20$. Its FDR and pFDR are both $0.10$, but our
requirement at level $0.10$ excludes the selection made under the
second configuration. Low-error or empty outputs cannot compensate
for that violation. Averaging our conditional bound gives pFDR
control over nonempty outputs and FDR control over all outputs.
Returning nothing remains valid.

We measure performance by \emph{yield}, the expected number of true
discoveries per test candidate, and call its smallest value over
compatible mixtures the \emph{guaranteed yield}. Conditional control
can reduce yield compared with FDR or pFDR control alone. Our goal
is to maximize guaranteed yield while meeting this stronger error
requirement.

For test batches of a fixed size, the rule counts how many candidates
are available in each cell and decides how many to select from each
cell. It may randomize among choices that satisfy the conditional
error bound. For example, with three candidates in cell 1 and two
in cell 2, one choice is to select two from cell 1 and one from
cell 2, provided this choice is valid. A finite linear program (LP)
computes the probabilities of these choices in advance for each
combination of available counts. Expected yield under each mixture
is linear in the probabilities, allowing the LP to maximize
guaranteed yield exactly. For a new batch, the rule uses the
probabilities corresponding to its observed counts, chooses how
many candidates to select, and selects that many from each cell
in a fixed index order. It uses neither exact scores within cells
nor unknown labels.

We compare two ways of checking whether a selection meets the error
bound. Under \emph{shared protection}, we compute its conditional
expected FDP under each compatible mixture and require the largest
value to be at most $\alpha$. Each calculation uses the non-target
probabilities specified by one mixture. Under \emph{separate
protection}, we first take the largest non-target probability in each
cell and evaluate the selection using these cellwise maxima. Both
checks imply the required conditional guarantee, but separate
protection can reject valid selections because the maxima need not
occur together in any compatible population.

For example, suppose two cells each contain $10\%$ of the test
population and a third contains the remaining $80\%$, all non-targets.
A label-shift construction in \Cref{app:fiber} gives the compatible
non-target probabilities
\[
 \ell_1(t)=0.20t,\qquad \ell_2(t)=0.20(1-t),\qquad
 \ell_3(t)=1,\qquad 0\le t\le1.
\]
The same unknown $t$ applies to all cells. Selecting one candidate
from each of the first two cells gives worst-case conditional
expected FDP
\[
 \sup_{t\in[0,1]}\frac{\ell_1(t)+\ell_2(t)}2=0.10.
\]
Separate protection instead gives $(0.20+0.20)/2=0.20$, although
no compatible population has both probabilities equal to $0.20$.
At level $0.10$, shared protection permits this selection whenever
both cells are present. Separate protection permits no nonempty
selection with the same conditional guarantee.

Our main results explain when the optimized rule can select,
how much yield it achieves, and what is lost by using separate
protection.
\begin{enumerate}[leftmargin=*,label=(\roman*)]
\item \emph{Maximizing yield also maximizes activity.}
The LP maximizes guaranteed yield among all rules using the chosen
cells and satisfying conditional error control
(\Cref{lem:program}). Every optimizer makes a nonempty selection
whenever the observed cell counts allow one.
It therefore also maximizes \emph{activity}, the probability of
nonempty selection, without requiring a separate objective.

\item \emph{The error threshold for nonempty selection.}
For each batch size, we determine the smallest error level that
permits the LP to make a nonempty selection
(\Cref{thm:conditional-lp}). This threshold does not increase as batch size
grows. At any level strictly above its limit, the probability of
nonempty selection approaches one. This can hold even at levels
where separate protection requires empty outputs at every batch size.

\item \emph{The yield achievable as batch size grows.}
We give an upper bound on optimal guaranteed yield at every batch
size and show that the optimizer's yield converges to this bound
at error levels strictly above the limiting threshold
(\Cref{cor:optimized}). A smaller LP computes the bound.
The corresponding calculation for separate protection gives the
exact limiting yield loss caused by replacing shared protection
with separate protection (\Cref{sec:optimized-guarantees}).

\item \emph{When yield approaches its maximum possible value.}
We consider a model in which all targets lie in a group of cells
that are equally frequent in the test population. The group's
pooled non-target rate is known, but the non-targets may be
distributed among its cells in any way consistent with that rate
(\Cref{sec:balanced}). At an error level equal to this pooled rate,
we determine the optimizer explicitly for every batch size.
At this level or above, its guaranteed yield approaches the test
target proportion, the largest possible yield
(\Cref{cor:balanced}).
\end{enumerate}

The numerical examples show the optimized decisions and compare
shared and separate protection, including a case where they agree.
These population calculations establish possible gains under known
observable distributions. They do not establish how often gains
occur in applications or justify substituting estimated distributions.
The finite LP also grows with the number of cells and batch size,
so its exact formulation does not by itself ensure scalability.

\Cref{sec:model} defines the problem, and \Cref{sec:computation}
presents the conditional LP and its application to a test batch.
\Cref{sec:frontiers} gives the theoretical results, followed by
the numerical examples in \Cref{sec:evidence}.
\Cref{app:conditional-proofs,app:balanced} provide the main proofs.
\Cref{app:labelshift-models} gives the label-shift constructions,
and \Cref{app:risk-geometry} gives additional error-evaluation details.
\Cref{app:average-criteria,app:oracle-comparison,app:fdr-numerics}
provide benchmarks under the weaker FDR and pFDR requirements.

\section{Related Work}
\label{sec:related}

Label-shift methods estimate changing class proportions through
likelihood maximization \citep{SaerensM2002neco,AlexandariAM2020icml}
or moment matching, as in Black Box Shift Estimation
\citep{LiptonZ2018icml}.
\citet{GargS2020neurips} connect these approaches and characterize
conditions for identification and consistent estimation.
Their Lemma~1 shows that linear independence of the
class-conditional distributions in the chosen representation is
sufficient to identify the test mixture. For a finite partition,
this becomes linear independence of the class-conditional cell
probability vectors. Our framework allows several mixtures to
remain compatible even when these vectors and the test cell
probabilities are known.

Partial identification concerns what the observable distribution
and model assumptions determine about an unknown population
\citep{TamerE2010are}. Closely related mixture ambiguity arises in
empirical Bayes analysis.
\citet{IgnatiadisN2022jasa} construct confidence intervals for
posterior quantities with asymptotic frequentist coverage, including
cases where those quantities are only partially identified.
\citet{GuJ2025arxiv} examine this issue in discrimination detection.
Each job has a pair of callback probabilities, one for each
applicant group. Different distributions of these pairs across jobs
can produce the same distribution of observed callback counts while
implying different posterior probabilities of discrimination.
After discretization, their compatibility constraints form a
finite mixture equation of the same form as ours.
They account for both this ambiguity and sampling uncertainty
when constructing confidence intervals. We take the observable
distributions as known and use the remaining ambiguity to
constrain selection decisions.

\citet{KlineP2021econometrica} provide a direct precedent
for robust decisions under such ambiguity. They evaluate
investigation rules by their worst expected loss over an identified
set of latent distributions. A single latent distribution governs
all evidence patterns. After discretization, an LP computes the
worst loss for each rule, allowing rules to be compared.
Their supplementary Appendix~A, Lemma~A1, also establishes pFDR
control for posterior-cutoff rules.
Our problem instead maximizes guaranteed true-discovery yield
subject to a conditional expected-FDP bound for every nonempty
selection under every compatible mixture.

Conditional expected-FDP control is established in Bayesian multiple testing.
\citet{MullerP2007bayes} express this expectation as the
average posterior non-target probability among selected candidates.
For clustering with abstention,
\citet{MarandonA2025sjos} use an analogous constraint
on posterior misclassification probabilities. When the mixture
parameters are known, their oracle selects the largest set whose
average posterior error is at most the prescribed level.
Their analysis of the plug-in procedure bounds the effect of
parameter estimation error.
These are precedents for selection based on conditional expected
error. We evaluate that error separately under each compatible
population, without choosing one mixture or placing a prior on
the unknown mixture.

Optimization under false-discovery constraints also has a
substantial history.
\citet{HellerR2021jrssb} maximize expected true discoveries under
FDR or pFDR control in the two-group model. Their optimal
thresholds can depend on the full vector of test statistics.
\citet{RossetS2022jrssb} formulate optimal and maximin multiple
testing procedures through mathematical programming.
Our finite LP follows this general approach, with decisions
expressed as selected counts from cells and a conditional error
constraint imposed under every compatible mixture.
For the weaker pFDR criterion,
\citet[Theorem~1]{StoreyJD2003aos} identifies pFDR with the non-target
probability conditional on selection when independent candidates
are selected by the same fixed rule. Our pFDR benchmark uses a
related average-proportion representation and Sion's minimax
theorem \citep{SionM1958pjm}; its finite-batch attainability is
established separately in \Cref{app:precision-floor}.

Separate protection replaces compatible combinations of cell
probabilities by every combination from their individual ranges.
This \emph{rectangular uncertainty set} discards restrictions
linking the cells. Related restrictions on uncertainty appear
in robust dynamic programming
\citep{IyengarGN2005moor,NilimA2005or}, where rectangularity allows
transition distributions to vary separately across states and
actions. Our setting concerns a single set of cell non-target
probabilities rather than a sequential decision problem.
We quantify how the enlargement restricts valid selections and
reduces guaranteed yield. If one compatible mixture attains every
cell maximum, shared and separate protection agree
(\Cref{rem:dominating-world}).

Conformal selection obtains FDR guarantees through calibration.
\citet{JinY2023jmlr} construct conformal p-values from prediction
scores and apply the Benjamini--Hochberg procedure under suitable
exchangeability and score assumptions.
Weighted conformal prediction addresses covariate shift
\citep{TibshiraniR2019neurips} and label shift
\citep{PodkopaevA2021uai}, while weighted conformalized selection
provides FDR control under covariate shift
\citep{JinY2026biometrika}.
\citet{Choi2026arxiv_nccs} analyzes cfBH and its null-calibrated
variant cfBH0 under prevalence shift, giving sharp large-sample
FDR bounds, restrictions from finite calibration, and bounds for
changes in non-target score distributions.
Fine-label shift in our model can change both the non-target
proportion and the composition of non-target subclasses, and
therefore their score distribution.

\citet{GazinU2025jrssb} explicitly allow label shift between
calibration and test populations. Their InfoSP procedure controls
the false coverage rate (FCR), the expected fraction of reported
prediction sets that fail to cover their outcomes.
With class-calibrated p-values, their Theorem~3.1 gives this
guarantee under a model that fixes the labels and preserves the
feature distribution within each class. Corollary~3.2 gives the
corresponding selection FDR guarantee, including selection of
candidates whose prediction sets exclude non-target classes.
The expectation averages over features at fixed labels.
Our conditional bound instead fixes the observed cells and
selected set and averages over the unknown target statuses.

\citet{SolomonI2026arxiv} optimize an oracle policy for informative
prediction sets and calibrate a practical procedure for
finite-sample FCR control. Their oracle constraint bounds the
expected number of coverage errors divided by the expected
number selected. Their label-shift analysis concerns a change
from the training distribution to the common distribution of
calibration and test data.
These guarantees differ from a bound on conditional expected
FDP for each observed test batch and nonempty selected set.

Our focus is guaranteed-yield optimization under that conditional
bound simultaneously over all compatible label-shift mixtures.
We characterize the optimized rule's finite-batch feasibility,
activity, and exact large-batch yield, including the loss from
separate protection. The analysis assumes known class-conditional
cell distributions and test cell probabilities. It does not
automatically provide the same guarantee after substituting
estimates, and the present paper makes no finite-data performance
comparison with conformal procedures.

\section{Problem Setup and Shared Uncertainty}
\label{sec:model}

The unknown test mixture determines the non-target probabilities
within cells. We retain every mixture consistent with the known
observable distributions, then require a conditional expected-FDP
bound under each one. Test candidates are independent draws from
one fixed compatible population. Robustness takes a worst case over
these populations, without placing probabilities on the mixtures.
We first define the compatible set, then the rule, its conditional
error requirement, and its yield objective.

\subsection{Cells and compatible mixtures}
\label{sec:feature-groups}
\label{sec:compatible-mixtures}

The selection rule uses a cell index to summarize a candidate's
features. The candidate's response class determines whether it is
a target. Let $X$ denote the original feature vector, taking values
in a feature space $\mathcal X$ that may be continuous or
high-dimensional. Fix a measurable partition of $\mathcal X$
into $d$ disjoint nonempty cells $\mathcal C_1,\ldots,\mathcal C_d$.
The map $\phi$ assigns each feature vector to its cell,
\[
 C=\phi(X)\in\{1,\ldots,d\},\qquad
 C=c\ \Longleftrightarrow\ X\in\mathcal C_c.
\]
For instance, score intervals $[0,0.3)$, $[0.3,0.7)$, and $[0.7,1]$
from a predictor with scores in $[0,1]$ induce three cells.
Candidates with scores $0.82$ and $0.91$ both have cell index $C=3$.
The rule uses this index without distinguishing their exact scores.
The score need not be a calibrated probability.

Prediction-score bins are one way to define cells, but cells can
also be defined by intervals of measured features, leaves of a
fixed decision tree, or clusters fitted on independent data.
The same partition is applied to source data,
test data, and future batches. Any fitted predictor or partition
is constructed using independent training data and then held fixed.
All statements below condition on it.

Let $Y\in\{1,\ldots,K\}$ denote the response class, such as a defect
category. It is observed in the labeled source data but unavailable
when selecting test candidates. Classes describe outcomes, whereas
cells describe regions of feature space. The screening criterion
labels each class as target or non-target, and several classes may
share a label. Let $\Kcal_0$ be the set of non-target classes and set
$Z=\ind\{Y\notin\Kcal_0\}$, where $\ind$ denotes an indicator.
Selecting a candidate with $Z=1$ is
a true discovery, and selecting one with $Z=0$ is a false discovery.

Let $P$ and $Q$ be the source and test distributions. Every modeled
class has positive source probability. Under label shift, the test
population mixes the source class-conditional feature distributions
with possibly different class proportions. At the cell level,
\begin{equation}
 Q(C=c,Y=k)=\Gamma_{ck}\lambda_k,
 \qquad
 \Gamma_{ck}=P(C=c\mid Y=k),\quad
 \lambda_k=Q(Y=k).
 \label{eq:labelshift}
\end{equation}
Column $k$ of the $d\times K$ matrix $\boldsymbol\Gamma$ is the
cell distribution of class $k$, so $\sum_c\Gamma_{ck}=1$.
Write $\boldsymbol\lambda=(\lambda_1,\ldots,\lambda_K)^\top$
for the vector of test class proportions. We allow $\lambda_k=0$, meaning that class $k$ is absent from the
test population. The joint formulation in \eqref{eq:labelshift}
remains well defined because the corresponding source column
contributes zero probability.

Throughout this paper, we treat $\boldsymbol\Gamma$ and the test cell
probabilities $\boldsymbol\mu=(\mu_1,\ldots,\mu_d)^\top$ as known
exactly, with $\mu_c=Q(C=c)>0$. Even with these quantities
known, the test class proportions may not be uniquely determined.
Summing \eqref{eq:labelshift} over classes gives
\[
 \mu_c=\sum_{k=1}^K\Gamma_{ck}\lambda_k,
 \qquad
 \boldsymbol\Gamma\boldsymbol\lambda=\boldsymbol\mu.
\]
Thus the test cell distribution is a mixture of the columns of
$\boldsymbol\Gamma$. Each nonnegative solution is a compatible
mixture. Collect these solutions in
\[
 \Lambda=\{\boldsymbol\lambda\ge0:
               \boldsymbol\Gamma\boldsymbol\lambda=\boldsymbol\mu\},
\]
which we assume is nonempty. Vector inequalities are componentwise,
and $\mathbf1$ and $\mathbf0$ denote vectors of ones and zeros
of the required dimension. The normalization
$\mathbf1^\top\boldsymbol\lambda=1$ follows from the mixture
equation because every column of $\boldsymbol\Gamma$ sums to one
and $\mathbf1^\top\boldsymbol\mu=1$.

Identification here is relative to the known
$\boldsymbol\Gamma$ and $\boldsymbol\mu$ for the chosen partition.
If $\Lambda$ contains exactly one vector, the test class proportions
are uniquely determined, or \emph{point identified}.
If several compatible vectors remain, the proportions are
\emph{partially identified} \citep{TamerE2010are}.
Both cases satisfy the same label-shift
assumption. Label shift specifies how the source and test populations
may differ. Identification concerns whether the available cell
distributions determine the test class proportions.

For example, if two response classes have identical cell
distributions, their contribution to every cell probability depends
only on their combined proportion. When this proportion is positive,
the cell probabilities cannot determine how it is divided between
the classes. If the two classes have different target statuses,
this ambiguity also affects the non-target probabilities within cells.
A sufficient condition for a unique mixture is
$\operatorname{rank}(\boldsymbol\Gamma)=K$, meaning that the
class-conditional cell probability vectors are linearly independent
\citep[Lemma~1]{GargS2020neurips}. This requires $d\ge K$,
but the matrix need not be square. When cells correspond to predicted
class labels, this becomes the confusion-matrix invertibility
condition used by Black Box Shift Estimation
\citep{LiptonZ2018icml}. Full column rank is sufficient but not
necessary for a particular $\boldsymbol\mu$, since nonnegativity
can still make the compatible mixture unique. Our framework covers
both cases.

To evaluate selection error, we need the non-target probability
within each cell. For each compatible mixture
$\boldsymbol\lambda\in\Lambda$, let $Q_{\boldsymbol\lambda}$
denote the corresponding joint distribution of $(C,Y)$
in \eqref{eq:labelshift}. The probability that a candidate in
cell $c$ is a non-target under this mixture is
\[
 \ell_c(\boldsymbol\lambda)
 =Q_{\boldsymbol\lambda}(Z=0\mid C=c)
 =\frac{\sum_{k\in\Kcal_0}\Gamma_{ck}\lambda_k}{\mu_c}.
\]
The numerator is the probability of being both a non-target and in
cell $c$. Dividing by the cell probability gives the non-target
proportion within that cell. Collect these probabilities in
$\boldsymbol\ell(\boldsymbol\lambda)
=(\ell_1(\boldsymbol\lambda),\ldots,\ell_d(\boldsymbol\lambda))^\top$.
Define the $d\times K$ matrix $\mathbf B$ and the set of compatible
non-target probability vectors by
\begin{equation}
 B_{ck}=\frac{\Gamma_{ck}}{\mu_c}\ind\{k\in\Kcal_0\},
 \qquad
 \boldsymbol\ell(\boldsymbol\lambda)=\mathbf B\boldsymbol\lambda,
 \qquad
 \mathcal E=\{\mathbf B\boldsymbol\lambda:
                         \boldsymbol\lambda\in\Lambda\}.
 \label{eq:fiber}
\end{equation}
We call $\mathcal E$ the \emph{posterior set}.
Here ``posterior'' means conditional on the observed cell.
We put no prior on $\boldsymbol\lambda$.
The vectors $\boldsymbol\lambda$ and $\boldsymbol\ell$ describe
different quantities. The former contains class proportions,
whereas the latter contains cell non-target probabilities.

Both $\Lambda$ and $\mathcal E$ are nonempty compact convex
polytopes. Every vector in $\mathcal E$ comes from one compatible
mixture, which determines the non-target probabilities in all cells.
Thus $\mathcal E$ retains the restrictions linking those probabilities.
Several compatible class mixtures can give the same vector
$\boldsymbol\ell$, so partial identification of the mixture need
not imply uncertainty about cell non-target probabilities.

The partition determines what information the rule can use.
Coarse cells may hide information that distinguishes compatible
mixtures or helps rank candidates within a cell. Finer cells retain
more detail but increase the number of batch states and possible
selections. All attainable limits below concern rules using the
chosen cells.

We assume $\mu_c>0$ for every retained cell.
If $\mu_c=0$, the mixture equation forces $\lambda_k=0$
for every class with $\Gamma_{ck}>0$.
These restrictions must be imposed before removing the
zero-probability cell from the representation.

\subsection{The selection rule and its required guarantee}
\label{sec:selection-objective}

A test batch contains $m\ge1$ independent candidates from one
compatible population. Candidate $j$ has observed cell index
$C_j=\phi(X_j)$ and unknown target status $Z_j$, where $X_j$
is its feature vector. Write $C_{1:m}=(C_1,\ldots,C_m)$.
The rule counts the available
candidates in each cell,
\[
 N_c=\sum_{j=1}^m\ind\{C_j=c\},\qquad
 \mathbf N=(N_1,\ldots,N_d)^\top.
\]
After observing $\mathbf N=\mathbf n=(n_1,\ldots,n_d)^\top$,
it chooses integer counts $\mathbf r=(r_1,\ldots,r_d)^\top$
satisfying $0\le r_c\le n_c$. Thus $n_c$ is the
number available and $r_c$ is the number to select from cell $c$.
The choice $\mathbf r=\mathbf0$ selects nothing.

Let $\mathbf R=(R_1,\ldots,R_d)^\top$ denote the random selected
counts. A randomized
rule is specified by
\[
 \psi_{\mathbf n,\mathbf r}
 =\Prob_\psi(\mathbf R=\mathbf r\mid\mathbf N=\mathbf n),
 \qquad \psi_{\mathbf n,\mathbf r}\ge0,
 \qquad \sum_{0\le\mathbf r\le\mathbf n}\psi_{\mathbf n,\mathbf r}=1,
\]
where the sum is over integer vectors. These are probabilities of
selection decisions, not probabilities that candidates are targets.
For example, with $\mathbf n=(3,2,1)^\top$, the rule could choose
$(2,1,0)^\top$ with probability $0.7$ and $(1,1,0)^\top$ with
probability $0.3$. A deterministic rule assigns probability one to
one choice for each $\mathbf n$. The full array
$\boldsymbol\psi=(\psi_{\mathbf n,\mathbf r})$ is chosen before the
batch arrives. The LP in \Cref{sec:computation} determines this array.

Once $\mathbf r$ is chosen, select $r_c$ candidate indices from
each cell $c$, using a fixed index order or uniform sampling
without replacement. Their union is the selected set $S$.
More generally, a rule is \emph{observable} if
$S=\psi(C_{1:m},U)$, where the random seed $U$ is independent
of the entire test batch. It may use cell indices and candidate order, but
not labels or exact features within cells. \Cref{lem:program} shows
that optimizing the count probabilities loses no attainable
performance relative to this entire class.

Write
\[
 R=|S|=\sum_cR_c,\qquad V=\sum_{j\in S}(1-Z_j),\qquad
 T=R-V,\qquad \FDP=\frac{V}{R\vee1}.
\]
Here $V$ and $T$ count false and true discoveries, and $R\vee1=
\max\{R,1\}$ makes FDP zero for an empty output. A compatible
vector $\boldsymbol\ell$ specifies the distribution $Q_{\boldsymbol\ell}$
of $(C,Z)$ through
\[
 Q_{\boldsymbol\ell}(C=c,Z=0)=\mu_c\ell_c,\qquad
 Q_{\boldsymbol\ell}(C=c,Z=1)=\mu_c(1-\ell_c).
\]
Unconditional expectations hold this population fixed and average
over test candidates and the rule's randomness. Once the observed
cell indices $C_{1:m}$ and selected set $S$ are fixed, the selected
counts are fixed as well. The rule uses no unknown labels, and its
random seed is independent, so selecting a candidate in cell $c$
does not change its non-target probability $\ell_c$. Averaging only
over the unknown target statuses gives
\begin{equation}
 \E_{Q_{\boldsymbol\ell}}[\FDP\mid C_{1:m},S]
 =\frac{\mathbf R^\top\boldsymbol\ell}{R\vee1}.
 \label{eq:conditional-identity}
\end{equation}
Our primary requirement, \emph{conditional error control} at level
$0\le\alpha<1$, is
\begin{equation}
 \E_{Q_{\boldsymbol\ell}}[\FDP\mid C_{1:m},S]\le\alpha
 \quad\text{on }\{R>0\},\qquad
 \text{for every }\boldsymbol\ell\in\mathcal E.
 \label{eq:conditional-control}
\end{equation}
Here the batch's cell indices and the selected set are held fixed.
Only the unknown target statuses are averaged over. The inequality
must hold for every nonempty output that can occur and every
compatible population. It bounds an expectation, so it does not
require the realized FDP to be at most $\alpha$ for every assignment
of the unknown labels. The conditioning concerns $C_{1:m}$ and $S$,
not the full feature vectors within cells.

To see how this differs from FDR and pFDR, recall that
\[
 \FDR_{\boldsymbol\ell}=\E_{Q_{\boldsymbol\ell}}\FDP,
 \qquad
 \pFDR_{\boldsymbol\ell}
 =\E_{Q_{\boldsymbol\ell}}[\FDP\mid R>0].
\]
The first averages over all outputs, with FDP zero for an empty
selection. The second averages only over nonempty outputs and is
defined when $\Prob(R>0)>0$. Averaging
\eqref{eq:conditional-control} over nonempty outputs, then including
empty ones, gives
\[
 \pFDR_{\boldsymbol\ell}\le\alpha,
 \qquad
 \FDR_{\boldsymbol\ell}
 =\Prob(R>0)\pFDR_{\boldsymbol\ell}
 \le\alpha\Prob(R>0)\le\alpha.
\]
For the always-empty rule, FDR is zero and pFDR is undefined.
The converse implications need not hold. An average can remain
below $\alpha$ even when some outputs have conditional expected
FDP above $\alpha$, as in the introductory example.

By \eqref{eq:conditional-identity}, conditional control is equivalent to
\begin{equation}
 \max_{\boldsymbol\ell\in\mathcal E}\mathbf r^\top\boldsymbol\ell
 \le\alpha\mathbf1^\top\mathbf r
 \quad\text{whenever }\psi_{\mathbf n,\mathbf r}>0
 \text{ and }\mathbf r\ne\mathbf0.
 \label{eq:valid-selection}
\end{equation}
We call such a selected-count vector \emph{conditionally valid},
or simply \emph{valid} when the criterion is clear. Every nonempty
vector assigned positive probability must satisfy this inequality,
however small its probability. Randomization can choose among valid
selections, but cannot make an invalid selection valid by mixing
it with a lower-error or empty output.

Define activity and yield by
\begin{equation}
 \mathsf A(\psi)=\Prob(R>0),\qquad
 \Yield_{\boldsymbol\ell}(\psi)=\E_{Q_{\boldsymbol\ell}}T/m.
 \label{eq:criteria}
\end{equation}
Activity is the probability of a nonempty output. Yield averages
true discoveries over batches and the rule's choices, and divides
by the number of test candidates. Thus the error bound is conditional
on each output, while the yield objective remains an average.
All compatible populations have the same cell distribution, so
activity and the distribution of selected counts do not depend on
$\boldsymbol\ell$. Yield generally does. The \emph{guaranteed yield}
is its smallest value over $\mathcal E$. Our optimization problem is
\begin{equation}
 \begin{aligned}
 \mathcal Y_m^{\rm cond}(\alpha)
 ={}&\max_\psi\ \min_{\boldsymbol\ell\in\mathcal E}
                         \Yield_{\boldsymbol\ell}(\psi)\\
 &\text{subject to conditional error control in
 \eqref{eq:conditional-control}.}
 \end{aligned}
 \label{eq:value}
\end{equation}
The known $\boldsymbol\mu$ and $\mathcal E$ are suppressed in this
notation. The always-empty rule is feasible and has yield zero.

The optimization in \eqref{eq:value} enforces the conditional
requirement throughout. \Cref{app:average-criteria} gives benchmark
problems obtained by replacing it with FDR or pFDR control alone.
Those weaker constraints can allow larger yield by admitting
selections that fail \eqref{eq:valid-selection}.

\subsection{Shared and separate protection}
\label{sec:shared-versus-separate}

Shared and separate protection impose the same conditional error
level $\alpha$. They differ in which combinations of cell non-target
probabilities are checked. For a nonempty selected-count vector
$\mathbf r$, shared protection checks
\[
 \max_{\boldsymbol\ell\in\mathcal E}
       \frac{\mathbf r^\top\boldsymbol\ell}{\mathbf1^\top\mathbf r}
 \le\alpha.
\]
Each vector in the maximization comes from one compatible mixture.
We cannot combine one cell's probability from one mixture with
another cell's probability from a different mixture.

Separate protection first computes each cell's largest compatible
non-target probability,
\[
 \bar\ell_c=\max_{\boldsymbol\ell\in\mathcal E}\ell_c,
 \qquad
 \bar{\boldsymbol\ell}=(\bar\ell_1,\ldots,\bar\ell_d)^\top.
\]
It then requires
$\mathbf r^\top\bar{\boldsymbol\ell}\le\alpha\mathbf1^\top\mathbf r$.
It is equivalent to replacing $\mathcal E$ in the error constraint by
\[
 \mathcal E^{\rm rect}
 =\prod_c[\min_{\boldsymbol\ell\in\mathcal E}\ell_c,\bar\ell_c].
\]
This rectangle permits every combination of individual cell
probabilities. Since the selected counts are nonnegative, its
worst case is $\bar{\boldsymbol\ell}$, which need not belong to
$\mathcal E$. Separate protection can therefore exclude selections
that satisfy the error bound in every compatible population.
The introductory example illustrates this difference.

In all comparisons, we evaluate guaranteed yield over the original
set $\mathcal E$. Every separately valid selection is shared valid,
so separate protection cannot increase the optimal guaranteed yield.
Any gain from shared protection retains the same bound for each
nonempty output under every compatible population. It comes from
removing impossible combinations of cell probabilities from the
error check, not from averaging away a violation.

\begin{remark}[When separate protection loses nothing]
\label{rem:dominating-world}
If $\bar{\boldsymbol\ell}\in\mathcal E$, one compatible population
attains every cell maximum. It then maximizes the conditional expected
FDP of every selection and the FDR and pFDR of every rule. It also
minimizes every rule's yield. Consequently, shared and separate
protection admit the same rules and have the same optimal guaranteed
yield under each error criterion. This follows directly from the
nonnegativity of selected counts: expected false discoveries increase
with each cell's non-target probability, while expected true
discoveries decrease. Partial identification alone therefore does
not imply an advantage for shared protection.
\end{remark}

\section{Computing the Optimal Conditional Rule}
\label{sec:computation}

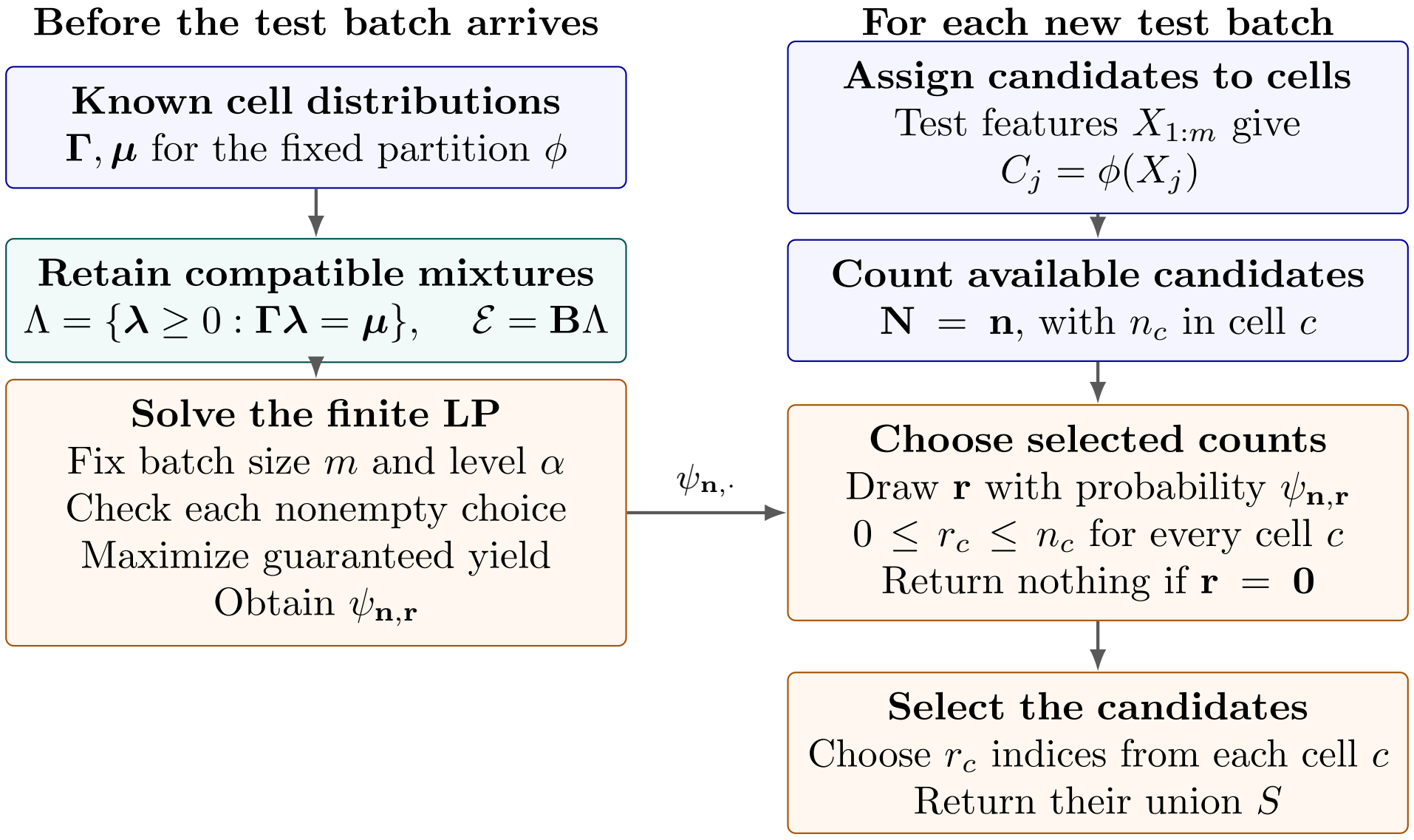
\begin{figure}[!htbp]
\centering
\begin{tikzpicture}[
  box/.style={draw,rounded corners=2pt,align=center,
    text width=5.2cm,minimum height=1.0cm,inner sep=5pt,font=\small},
  observed/.style={box,draw=blue!60!black,fill=blue!4},
  compatible/.style={box,draw=teal!65!black,fill=teal!5},
  decision/.style={box,draw=orange!65!black,fill=orange!6},
  flow/.style={-{Latex[length=2mm]},thick,draw=black!65}]

\node[font=\small\bfseries] at (-3.5,0.95)
  {Before the test batch arrives};
\node[font=\small\bfseries] at (3.5,0.95)
  {For each new test batch};

\node[observed] (known) at (-3.5,0)
  {\textbf{Known cell distributions}\\
   $\boldsymbol\Gamma,\boldsymbol\mu$ for the fixed partition $\phi$};
\node[compatible] (posterior) at (-3.5,-1.55)
  {\textbf{Retain compatible mixtures}\\
   $\Lambda=\{\boldsymbol\lambda\ge0:
       \boldsymbol\Gamma\boldsymbol\lambda=\boldsymbol\mu\}$,
   \quad $\mathcal E=\mathbf B\Lambda$};
\node[decision,minimum height=1.65cm] (optimize) at (-3.5,-3.45)
  {\textbf{Solve the finite LP}\\
   Fix batch size $m$ and level $\alpha$\\
   Check each nonempty choice\\
   Maximize guaranteed yield\\
   Obtain $\psi_{\mathbf n,\mathbf r}$};

\node[observed] (batch) at (3.5,0)
  {\textbf{Assign candidates to cells}\\
   Test features $X_{1:m}$ give\\
   \mbox{$C_j=\phi(X_j)$}};
\node[observed] (counts) at (3.5,-1.55)
  {\textbf{Count available candidates}\\
   $\mathbf N=\mathbf n$, with $n_c$ in cell $c$};
\node[decision,minimum height=1.35cm] (draw) at (3.5,-3.45)
  {\textbf{Choose selected counts}\\
   Draw $\mathbf r$ with probability
   $\psi_{\mathbf n,\mathbf r}$\\
   $0\le r_c\le n_c$ for every cell $c$\\
   Return nothing if $\mathbf r=\mathbf0$};
\node[decision] (select) at (3.5,-5.6)
  {\textbf{Select the candidates}\\
   Choose $r_c$ indices from each cell $c$\\
   Return their union $S$};

\draw[flow] (known) -- (posterior);
\draw[flow] (posterior) -- (optimize);
\draw[flow] (batch) -- (counts);
\draw[flow] (counts) -- (draw);
\draw[flow] (draw) -- (select);
\draw[flow] (optimize.east) -- node[above,font=\footnotesize,
  align=center] {$\psi_{\mathbf n,\cdot}$} (draw.west);
\end{tikzpicture}
\caption{Computing and applying a selection rule with the same fixed
partition. The LP is solved before the test batch arrives, using known
distributions. Every nonempty choice assigned positive probability
has conditional expected FDP at most $\alpha$ under every compatible
mixture. For new counts $\mathbf n$, the rule draws selected counts
$\mathbf r$ from the computed probabilities and chooses candidate
indices within each cell. No further optimization is needed.}
\label{fig:robust-pipeline}
\end{figure}

We now compute the probabilities $\psi_{\mathbf n,\mathbf r}$
that define the selection rule. With $\boldsymbol\mu$ and
$\mathcal E$ known, a finite LP maximizes guaranteed yield using
only selections that satisfy \eqref{eq:valid-selection}. We call it
the \emph{conditional LP} because it checks expected FDP separately
for each nonempty choice, before assigning probabilities to those
choices. The LP is solved before the test batch arrives. For new
counts $\mathbf N=\mathbf n$, the rule draws $\mathbf r$ with the
computed probability $\psi_{\mathbf n,\mathbf r}$. We first present
the LP, then explain its constraints, coefficients, and application.
\Cref{fig:robust-pipeline} gives an overview.

\subsection{Optimizing the selection probabilities}
\label{sec:batch-lp}

For observed cell counts $\mathbf N=\mathbf n$, we optimize the
probabilities $\psi_{\mathbf n,\mathbf r}$ of the possible selected
counts. Write
\[
 \Ncal_m=\{\mathbf n\in\mathbb Z_{\ge0}^d:\mathbf1^\top\mathbf n=m\},
 \qquad
 \Acal(\mathbf n)=\{\mathbf r\in\mathbb Z_{\ge0}^d:0\le\mathbf r\le\mathbf n\}.
\]
These are the possible available counts and feasible selected counts.
To impose conditional control, retain only
\begin{equation}
 \Acal_\alpha^{\rm cond}(\mathbf n)
 =\{\mathbf0\}\cup
 \left\{\mathbf r\in\Acal(\mathbf n)\setminus\{\mathbf0\}:
   \max_{\boldsymbol\ell\in\mathcal E}\mathbf r^\top\boldsymbol\ell
        \le\alpha\mathbf1^\top\mathbf r\right\}.
 \label{eq:conditional-actions}
\end{equation}
Let $\boldsymbol\ell^{(1)},\ldots,\boldsymbol\ell^{(n_{\rm v})}$
be the $n_{\rm v}$ vertices of the polytope $\mathcal E$, and write
$\Yield_j(\boldsymbol\psi)$ for yield under vertex $j$.
Introduce $\beta$ as a yield lower bound for every compatible
population. The conditional LP is
\begin{equation}
 \begin{aligned}
 \max_{\boldsymbol\psi,\beta}\quad &\beta\\
 \text{subject to}\quad
 &\psi_{\mathbf n,\mathbf r}\ge0
   &&(\mathbf n\in\Ncal_m,\ \mathbf r\in\Acal_\alpha^{\rm cond}(\mathbf n)),\\
 &\sum_{\mathbf r\in\Acal_\alpha^{\rm cond}(\mathbf n)}
       \psi_{\mathbf n,\mathbf r}=1
   &&(\mathbf n\in\Ncal_m),\\
 &\beta\le\Yield_j(\boldsymbol\psi)
   &&(j=1,\ldots,n_{\rm v}).
 \end{aligned}
 \label{eq:program}
\end{equation}
The first two constraints make the choices for each available-count
vector a probability distribution. Conditional validity is already
enforced by the allowed choices in \eqref{eq:conditional-actions}.
An invalid selection has probability zero, regardless of how rarely
its batch occurs or how small a probability the LP might otherwise
assign to it. The last constraints require yield at least $\beta$
in every compatible population. Maximizing $\beta$ therefore
maximizes guaranteed yield. No separate FDR or pFDR constraint is
needed, because both follow from the conditional check.

The vertices suffice because every vector in $\mathcal E$ is a
convex combination of them. Conditional expected error and yield
are affine in $\boldsymbol\ell$, so bounds at every vertex hold
throughout the set. For example, the introductory set has vertices
$(0.20,0,1)^\top$ and $(0,0.20,1)^\top$. In
\eqref{eq:conditional-actions}, the maximum can therefore be replaced
by $\max_j\mathbf r^\top\boldsymbol\ell^{(j)}$. The same validity
check can be computed by an LP over compatible mixtures, without
enumerating posterior vertices (\Cref{app:risk-geometry}).

To calculate the LP coefficients, define the expected error and
yield for fixed selected counts under vertex $j$,
\begin{equation}
 \fdp_j(\mathbf r)=
 \frac{\mathbf r^\top\boldsymbol\ell^{(j)}}{(\mathbf1^\top\mathbf r)\vee1},
 \qquad
 \yield_j(\mathbf r)=
 \frac{\mathbf r^\top(\mathbf1-\boldsymbol\ell^{(j)})}{m}.
 \label{eq:state-costs}
\end{equation}
The first is conditional expected FDP for the selected set.
Its value depends on the observed cell indices and chosen set only
through $\mathbf r$. The second is the expected number of true
discoveries in that selection divided by batch size $m$. Both
average over unknown target statuses and are zero for an empty
selection. To compute yield and activity across batches, the
probability of available counts $\mathbf n$ is
\[
 b_{\boldsymbol\mu}(\mathbf n)=\frac{m!}{\prod_c n_c!}\prod_c\mu_c^{n_c}.
\]
The probability of observing these counts and then selecting $\mathbf r$
is $b_{\boldsymbol\mu}(\mathbf n)\psi_{\mathbf n,\mathbf r}$.
Consequently, the rule's yield and activity are
\begin{equation}
 \begin{pmatrix}
 \Yield_j(\boldsymbol\psi)\\
 \mathsf A(\boldsymbol\psi)
 \end{pmatrix}
 =\sum_{\mathbf n\in\Ncal_m}b_{\boldsymbol\mu}(\mathbf n)
   \sum_{\mathbf r\in\Acal_\alpha^{\rm cond}(\mathbf n)}
       \psi_{\mathbf n,\mathbf r}
 \begin{pmatrix}
 \yield_j(\mathbf r)\\
 \ind\{\mathbf r\ne\mathbf0\}
 \end{pmatrix}.
 \label{eq:rule-averages}
\end{equation}
The inner sum averages over the rule's choices, and the outer sum
averages over available counts. These averages determine yield and
activity. The error bound has already been imposed on each allowed
nonempty choice. All coefficients are known. The variables are
the decision probabilities $\psi_{\mathbf n,\mathbf r}$ and their
common yield bound $\beta$.

The following lemma establishes both optimality over observable
rules and a useful property of the optimizer. Define
\begin{equation}
 \mathsf A_m^{\max}(\alpha)
 =\sum_{\mathbf n\in\Ncal_m}b_{\boldsymbol\mu}(\mathbf n)
      \ind\{\Acal_\alpha^{\rm cond}(\mathbf n)\ne\{\mathbf0\}\}.
 \label{eq:max-activity}
\end{equation}
This is the probability that the observed batch admits at least
one conditionally valid nonempty selection.

\begin{lemma}[Exact optimization and selection whenever possible]
\label{lem:program}
The LP \eqref{eq:program} has an optimal solution, and its value is
$\mathcal Y_m^{\rm cond}(\alpha)$ in \eqref{eq:value}. Every optimal
solution defines an observable rule attaining this value. Conversely,
every observable rule satisfying conditional control has a
conditionally valid count-based representation with the same
distribution of selected counts. It therefore has the same activity,
FDR, pFDR when defined, and yield in every compatible population.
For $0\le\alpha<1$, every optimal solution selects with probability
one whenever the observed counts admit a valid nonempty selection.
Its activity is therefore $\mathsf A_m^{\max}(\alpha)$.
For $a_0\in[0,1]$, an additional requirement
$\mathsf A\ge a_0$ is feasible exactly
when $a_0\le\mathsf A_m^{\max}(\alpha)$ and, whenever feasible,
does not change the optimal yield.
\end{lemma}

\begin{proof}
The distribution of $C_{1:m}$ and the rule's independent seed
is common to all compatible populations. An observable rule
therefore induces the same probabilities
$\Prob(\mathbf R=\mathbf r\mid\mathbf N=\mathbf n)$ in each one.
By \eqref{eq:conditional-identity}, conditional expected FDP and
expected true discoveries depend on the observed cells and selected
set only through $\mathbf r$, and equal $\mathbf r^\top\boldsymbol\ell/
((\mathbf1^\top\mathbf r)\vee1)$ and
$\mathbf r^\top(\mathbf1-\boldsymbol\ell)$. Thus validity is
equivalent to support on
$\Acal_\alpha^{\rm cond}(\mathbf n)$. Its performance is exactly
\eqref{eq:rule-averages}. Conversely, any such probability array
is implemented by drawing selected counts and selecting a fixed
index order within each cell. Vertex constraints suffice by affinity
in $\boldsymbol\ell$. The arrays form a nonempty compact product
of simplexes, and the continuous objective $\min_j\Yield_j$
attains its maximum.

Suppose an optimal rule returns nothing with positive probability
in a state admitting a valid nonempty $\mathbf r$. Move that
probability to $\mathbf r$. In every compatible population, this
selection gives at least $(1-\alpha)\mathbf1^\top\mathbf r>0$
expected true discoveries. Since the state has positive probability,
the change strictly increases guaranteed yield, a contradiction.
Thus every optimizer attains \eqref{eq:max-activity}, which is the
largest feasible activity. The assertion about $a_0$ follows.
\end{proof}

The LP formulation is a standard finite randomized-decision
construction \citep[Section~7.3]{BoydS2004book}. The activity
conclusion follows because every valid nonempty selection adds
positive expected true discoveries under every compatible mixture,
without using an error allowance from another output. The optimizer
therefore returns nothing exactly when no valid nonempty selection
is available. This conclusion uses $\alpha<1$ and is not a general
property of optimization under FDR or pFDR alone.

\subsection{Applying the computed rule}
\label{sec:apply}

The LP produces a table of probabilities before the test batch
arrives. For a new batch, count the candidates in each cell,
look up the row corresponding to $\mathbf N=\mathbf n$, and draw
selected counts $\mathbf r$ from that row. Select the first $r_c$
candidates in increasing index order within each cell $c$.
Return the empty set if $\mathbf r=\mathbf0$. No further optimization
is needed.

For example, $C_{1:5}=(1,2,1,3,2)$ gives
$\mathbf N=(2,2,1)^\top$. If the drawn selected counts are
$(1,1,0)^\top$, increasing index order selects $S=\{1,2\}$.
Uniform sampling without replacement within each cell is also
valid. Selecting the highest exact scores within a cell would use
additional information and is not covered by these guarantees.
For every nonempty set produced this way, the expected-FDP bound
still holds after observing both the cell indices and the selected
indices. The draw from the probability table cannot produce an
invalid selection. The LP imposes no fixed ratio between selected
counts in different batches.

There are $\binom{m+d-1}{d-1}$ possible available-count vectors and
$\binom{m+2d-1}{2d-1}$ feasible pairs $(\mathbf n,\mathbf r)$ before
conditional screening. The numerical examples use sizes permitting
direct enumeration. Exact finite formulation does not imply
scalability to arbitrary batch sizes or partitions.

\section{Feasibility, Activity, and Yield of the Conditional LP}
\label{sec:frontiers}

For a given batch size $m$ and error level $\alpha$, the LP in
\eqref{eq:program} computes the largest guaranteed yield attainable
under conditional error control. We now characterize how this
optimal value depends on batch size. In these comparisons,
$\boldsymbol\mu$, $\mathcal E$, and $\alpha$ are held fixed,
while each batch size has its own optimal rule, denoted by
$\psi_m^*$.
We first determine when the LP can make a nonempty selection
and how its probability of doing so changes as batches grow.
We then derive an upper bound on its optimal guaranteed yield
at every batch size and establish conditions under which that
bound is approached as $m\to\infty$.
The conditional expected-FDP bound is enforced for every
nonempty output at every finite batch size. The large-batch
analysis concerns how often the rule selects and how much
guaranteed yield it achieves.

\subsection{The error threshold for nonempty selection}
\label{sec:conditional-threshold}

We first determine whether the conditional LP can make a nonempty
selection at a given error level and batch size. We then examine
how its probability of nonempty selection changes as batches grow.

We use $\mathbf w=(w_1,\ldots,w_d)^\top$ to describe proportions
across cells and write
\[
 \Delta_d=\{\mathbf w\in\mathbb R^d:
             \mathbf w\ge0,\ \mathbf1^\top\mathbf w=1\}
\]
for the probability simplex. This set allows arbitrary real
proportions. For an actual nonempty selection with integer counts
$\mathbf r$, the proportions are
\[
 \mathbf w=\frac{\mathbf r}{\mathbf1^\top\mathbf r},
 \qquad w_c=\frac{r_c}{\sum_b r_b}.
\]
These proportions are always rational. For example, selecting
$\mathbf r=(2,1,0)^\top$ gives
$\mathbf w=(2/3,1/3,0)^\top$. Actual selected sets therefore use
rational vectors in $\Delta_d$. Their proportions describe
the selected candidates, whereas $\mu_c$ describes the test
population and $\psi_{\mathbf n,\mathbf r}$ is the probability of
choosing selected counts $\mathbf r$. The LP may choose different
proportions for different outputs.

For any real proportion vector $\mathbf w\in\Delta_d$, define
\[
 \sigma_{\mathcal E}(\mathbf w)
 =\max_{\boldsymbol\ell\in\mathcal E}
       \mathbf w^\top\boldsymbol\ell.
\]
When $\mathbf w$ comes from an actual selection, this is its largest
conditional expected FDP over compatible populations. That selection
is conditionally valid at level $\alpha$ exactly when
$\sigma_{\mathcal E}(\mathbf w)\le\alpha$.

A batch of size $m$ can supply at most $m$ selected candidates.
Minimizing the worst conditional error over nonempty integer count
vectors with total at most $m$ gives the finite-batch threshold
\begin{equation}
 \tau_m^{\rm cond}(\mathcal E)
 =\min_{\substack{\mathbf r\in\mathbb Z_{\ge0}^d\\
                  1\le\mathbf1^\top\mathbf r\le m}}
    \sigma_{\mathcal E}\!\left(
       \frac{\mathbf r}{\mathbf1^\top\mathbf r}\right).
 \label{eq:conditional-threshold}
\end{equation}
Every count vector in this minimum is available in some batch
with positive probability, because $\mu_c>0$ for every cell.
Thus the threshold concerns whether any batch can permit a valid
nonempty selection. It does not require such a selection to be
available in every batch.

To obtain a benchmark without the integer-count restriction, we
now minimize over the entire simplex,
\begin{equation}
 \tau(\mathcal E)
 =\min_{\mathbf w\in\Delta_d}\sigma_{\mathcal E}(\mathbf w).
 \label{eq:precision-floor}
\end{equation}
In this minimization, $\mathbf w$ is an unrestricted real proportion
vector, not necessarily the proportions of an actual selected set.
In particular, it may have irrational entries. This is a relaxation
used to analyze the threshold; the batch LP still selects integer
numbers of candidates. The following theorem shows that the
finite-batch thresholds approach this benchmark and specifies
when a finite selection can attain it exactly.

\begin{theorem}[Nonempty selection and batch size]
\label{thm:conditional-lp}
Let $\mathcal E\subseteq[0,1]^d$ be a nonempty polytope and
$\boldsymbol\mu\in\Delta_d$ with $\mu_c>0$ for every cell.
Fix an error level $0\le\alpha<1$. For each batch size $m\ge1$,
let $\psi_m^*$ be any optimal rule from \eqref{eq:program}.
Its activity is $\mathsf A_m^{\max}(\alpha)$, and the following
statements hold.

\begin{enumerate}[leftmargin=*,label=(\roman*)]
\item \emph{For a fixed batch size.}
The optimized rule makes a nonempty selection with positive
probability exactly when
\begin{equation}
 \mathsf A(\psi_m^*)>0
 \quad\Longleftrightarrow\quad
 \alpha\ge\tau_m^{\rm cond}(\mathcal E).
 \label{eq:lp-threshold}
\end{equation}
Below this threshold, every conditionally valid rule always
returns nothing.

\item \emph{As batch size grows.}
The finite-batch threshold is nonincreasing in $m$ and satisfies
\[
 \lim_{m\to\infty}\tau_m^{\rm cond}(\mathcal E)
 =\tau(\mathcal E).
\]
At any fixed error level strictly above this limit,
\[
 \alpha>\tau(\mathcal E)
 \quad\Longrightarrow\quad
 \mathsf A(\psi_m^*)\longrightarrow1.
\]
Thus the probability of a nonempty selection approaches one.

\item \emph{At the limiting error level.}
Suppose $\alpha=\tau(\mathcal E)<1$.
If some nonzero integer count vector
$\mathbf r\in\mathbb Z_{\ge0}^d$ attains the limiting error,
\[
 \sigma_{\mathcal E}\!\left(
   \frac{\mathbf r}{\mathbf1^\top\mathbf r}\right)
 =\tau(\mathcal E),
\]
then
\[
 \tau_m^{\rm cond}(\mathcal E)=\tau(\mathcal E)
 \qquad\text{for every }m\ge\mathbf1^\top\mathbf r,
\]
and $\mathsf A(\psi_m^*)\to1$ as $m\to\infty$.

If no such integer count vector exists, then
\[
 \tau_m^{\rm cond}(\mathcal E)>\tau(\mathcal E),
 \qquad
 \mathsf A(\psi_m^*)=0
 \qquad\text{for every finite }m.
\]
\end{enumerate}
\end{theorem}

The proof is in \Cref{app:conditional-proofs}.
The integer-count condition in part~(iii) is equivalent to
\eqref{eq:precision-floor} having at least one minimizer with
rational entries. Actual selected proportions are
always rational, but the unrestricted minimization need not have
a rational minimizer. For example, if $(1/2,1/2,0)^\top$ minimizes
\eqref{eq:precision-floor}, selecting one candidate from each of
the first two cells attains the benchmark. In that case,
$\tau_m^{\rm cond}(\mathcal E)=\tau(\mathcal E)$ for every
$m\ge2$, although the required cells need not be present in every
batch. If no minimizer is rational, every finite nonempty selection
has worst conditional error strictly above the benchmark, even
though such errors can approach it as batch size grows.

A sufficient condition for exact attainment is that all vertices
of $\mathcal E$ have rational coordinates. Then
\eqref{eq:precision-floor} can be written as an LP with rational
coefficients and has a rational minimizer. This condition concerns
the probabilities defining $\mathcal E$, rather than the fractions
in an actual selection.

Randomization cannot remove the integer-count restriction on
conditional control, because every nonempty selection assigned
positive probability must itself satisfy the error bound.
For comparison, pFDR averages over nonempty outputs. Those average
proportions need not be rational, so its lowest attainable
worst-case level is $\tau(\mathcal E)$ at every batch size
(\Cref{prop:precision-floor}). Conditional control can therefore
require a higher error level at a finite batch size, although
the two thresholds converge as batches grow.

For separate protection, the corresponding threshold is
\[
 \tau_{\rm rect}=\min_c\bar\ell_c.
\]
Every nonempty selection has separately evaluated error at least
$\tau_{\rm rect}$. Selecting only from a cell attaining this
minimum achieves that level whenever the cell is present.
Consequently, the separate-protection threshold is
$\tau_{\rm rect}$ for every batch size.

If
\[
 \tau(\mathcal E)<\alpha<\tau_{\rm rect},
\]
the shared LP's probability of nonempty selection approaches one,
whereas the separately protected conditional LP returns nothing
at every batch size. The same separation holds at
$\alpha=\tau(\mathcal E)$ when the unrestricted benchmark has a
rational minimizer and $\tau(\mathcal E)<\tau_{\rm rect}$.
This conclusion requires neither equally frequent cells nor a
known pooled non-target rate.

\subsection{The exact large-batch yield}
\label{sec:optimized-guarantees}

For each batch size $m$, the conditional LP in \eqref{eq:program}
maximizes guaranteed yield, with optimal value
$\mathcal Y_m^{\rm cond}(\alpha)$.
We derive an upper bound on this value and prove that, for every
fixed $\alpha>\tau(\mathcal E)$, the optimal guaranteed yield
converges to that bound as $m$ grows.
For a selection rule, let
\[
 \bar{\mathbf r}=(\bar r_1,\ldots,\bar r_d)^\top=\frac{\E\mathbf R}{m}.
\]
Consider the smaller LP
\begin{equation}
 \begin{aligned}
 \mathcal Y_\infty^{\rm cond}(\alpha)
 =\max_{\bar{\mathbf r},\beta}\quad &\beta\\
 \text{subject to}\quad
 &\mathbf0\le\bar{\mathbf r}\le\boldsymbol\mu,\\
 &\bar{\mathbf r}^\top(\boldsymbol\ell^{(j)}-\alpha\mathbf1)\le0
       &&(j=1,\ldots,n_{\rm v}),\\
 &\beta\le\bar{\mathbf r}^\top(\mathbf1-\boldsymbol\ell^{(j)})
       &&(j=1,\ldots,n_{\rm v}).
 \end{aligned}
 \label{eq:limiting-yield-lp}
\end{equation}

Here $\bar r_c$ is the expected number selected from cell $c$ per
test candidate, averaging over test batches and the rule's
randomization. All compatible populations have the same
distribution of observed cell counts. For a fixed selection
rule, they therefore also have the same $\bar{\mathbf r}$.

Each constraint follows from a property of a conditionally valid
selection rule. First, selected counts cannot exceed available
counts. Taking expectations in
$\mathbf0\le\mathbf R\le\mathbf N$ and using
$\E\mathbf N=m\boldsymbol\mu$ gives
$\mathbf0\le\bar{\mathbf r}\le\boldsymbol\mu$.

Second, multiplying the conditional expected-FDP bound by the
number selected gives
\[
 \mathbf R^\top
   (\boldsymbol\ell^{(j)}-\alpha\mathbf1)\le0
 \qquad(j=1,\ldots,n_{\rm v})
\]
for each nonempty output. The empty output also satisfies these
inequalities. Taking expectations and dividing by $m$ gives
the second set of constraints in \eqref{eq:limiting-yield-lp}.

Finally, yield at vertex $j$ is
$\bar{\mathbf r}^\top(\mathbf1-\boldsymbol\ell^{(j)})$.
The last constraints bound $\beta$ by yield at every vertex,
and hence under every compatible mixture.
Every conditionally valid selection rule therefore gives a
feasible pair $(\bar{\mathbf r},\beta)$, with $\beta$ equal to its
guaranteed yield.

The smaller LP optimizes over $\bar{\mathbf r}$ subject to these
necessary constraints. It does not require the existence of
a selection rule that produces these expected counts through
conditionally valid outputs at a given batch size.
Its feasible set can therefore include vectors that no such
rule can achieve. Its optimal value is consequently an upper
bound on the conditional LP's optimal guaranteed yield.

For a simple illustration, take $m=1$, two equally likely cells,
and one known compatible population with
\[
 \boldsymbol\mu=(0.50,0.50)^\top,\qquad
 \mathcal E=\{(0.10,0.50)^\top\},\qquad \alpha=0.30.
\]
A candidate from cell 1 can be selected, but a candidate from
cell 2 cannot: its conditional expected FDP would be $0.50$.
The conditional LP therefore selects exactly when cell 1 is
observed, giving
$\mathcal Y_1^{\rm cond}(0.30)=0.50(1-0.10)=0.45$.

The smaller LP permits $\bar{\mathbf r}=(0.50,0.50)^\top$,
because its error constraint is
\[
 0.50(0.10-0.30)+0.50(0.50-0.30)=0.
\]
This vector gives yield $0.50(0.90)+0.50(0.50)=0.70$,
the total target proportion, so
$\mathcal Y_\infty^{\rm cond}(0.30)=0.70$.
To obtain these expected counts when $m=1$, however, a rule
would have to select the candidate from either cell. It would
then violate conditional control whenever cell 2 is observed.
Thus $0.70$ is an upper bound, whereas the best conditionally
valid yield at this batch size is $0.45$.

The following result states when optimal guaranteed yield
converges to the upper bound as batch size grows.

\begin{corollary}[Finite-batch upper bound and exact limiting yield]
\label{cor:optimized}
Under the assumptions of \Cref{thm:conditional-lp}, the following
statements hold.
\begin{enumerate}[leftmargin=*,label=(\roman*)]
\item \emph{For every batch size.}
The optimal guaranteed yield satisfies
\[
 0\le\mathcal Y_m^{\rm cond}(\alpha)
 \le\mathcal Y_\infty^{\rm cond}(\alpha)
 \qquad(m\ge1).
\]

\item \emph{As batch size grows.}
For each fixed error level $\alpha>\tau(\mathcal E)$,
\begin{equation}
 \lim_{m\to\infty}\mathcal Y_m^{\rm cond}(\alpha)
 =\mathcal Y_\infty^{\rm cond}(\alpha).
 \label{eq:lp-yield-limit}
\end{equation}
At $\alpha=\tau(\mathcal E)$, the same convergence holds
if $\mathcal E$ has rational vertices.

\item \emph{Below the limiting error threshold.}
If $\alpha<\tau(\mathcal E)$, then
\[
 \mathcal Y_m^{\rm cond}(\alpha)
 =\mathcal Y_\infty^{\rm cond}(\alpha)=0
 \qquad(m\ge1).
\]
\end{enumerate}
\end{corollary}

The proof is in \Cref{app:conditional-proofs}.
The qualification at $\alpha=\tau(\mathcal E)<1$ matters.
If no nonzero integer count vector attains this error level,
the conditional LP has zero optimal yield at every finite
batch size, whereas the smaller LP has positive value.
Its upper bound is then not approached as batch size grows.

An equivalent expression explains what determines the upper bound.
For a nonzero feasible vector $\bar{\mathbf r}$, write
\[
 \bar{\mathbf r}=t\mathbf w,
 \qquad t=\mathbf1^\top\bar{\mathbf r},
 \qquad \mathbf w\in\Delta_d.
\]
When $\bar{\mathbf r}$ comes from a selection rule,
\[
 t=\frac{\E R}{m},
 \qquad w_c=\frac{\E R_c}{\E R}.
\]
Thus $t$ is the expected fraction selected, and $w_c$ describes
how much cell $c$ contributes to the expected total selected.
These are proportions in expected counts across test batches.
The proportions in individual outputs may vary.

For fixed $\mathbf w$, the availability constraint
$t\mathbf w\le\boldsymbol\mu$ permits
\[
 0\le t\le\kappa(\mathbf w),
 \qquad
 \kappa(\mathbf w)=\min_{c:w_c>0}\frac{\mu_c}{w_c}.
\]
Hence $\kappa(\mathbf w)$ is the largest selection fraction
allowed by the smaller LP's availability constraints.
For $t>0$, its error constraints reduce to
$\sigma_{\mathcal E}(\mathbf w)\le\alpha$.
Maximizing $\beta$ at $\bar{\mathbf r}=t\mathbf w$ gives
$t[1-\sigma_{\mathcal E}(\mathbf w)]$.
Because $\alpha<1$, this value increases with $t$.
Choosing $t=\kappa(\mathbf w)$ therefore gives
\begin{equation}
 \mathcal Y_\infty^{\rm cond}(\alpha)
 =\max_{\substack{\mathbf w\in\Delta_d\\
                   \sigma_{\mathcal E}(\mathbf w)\le\alpha}}
       \kappa(\mathbf w)
       [1-\sigma_{\mathcal E}(\mathbf w)],
 \label{eq:lp-yield-bound}
\end{equation}
with value zero if no such $\mathbf w$ exists.
The two factors are the allowed selection fraction and the
worst-case target fraction for those proportions.
This is an alternative expression for the smaller LP's value.
The selection rule is still computed by the conditional LP
in \eqref{eq:program}, which allows selected proportions to
vary across outputs.

To quantify the cost of separate protection, let
$\mathcal Y_m^{\rm sep}(\alpha)$ be the optimal guaranteed
yield of the separately protected version of the conditional LP.
Yield is evaluated over the original compatible set.
Define $\mathcal Y_\infty^{\rm sep}(\alpha)$ by replacing only
the error constraints in \eqref{eq:limiting-yield-lp} with
\[
 \bar{\mathbf r}^\top
   (\bar{\boldsymbol\ell}-\alpha\mathbf1)\le0.
\]
The yield constraints retain the original vertices, so both
forms of protection use the same definition of guaranteed yield.

For every $0\le\alpha<1$, the separately protected optimal
yield satisfies
\[
 \mathcal Y_m^{\rm sep}(\alpha)
 \le\mathcal Y_\infty^{\rm sep}(\alpha)
 \qquad(m\ge1),
\]
and
\[
 \lim_{m\to\infty}\mathcal Y_m^{\rm sep}(\alpha)
 =\mathcal Y_\infty^{\rm sep}(\alpha).
\]
These conclusions include the boundary
$\alpha=\tau_{\rm rect}<1$.
Consequently, whenever \eqref{eq:lp-yield-limit} holds,
\begin{equation}
 \lim_{m\to\infty}
 \bigl[\mathcal Y_m^{\rm cond}(\alpha)
       -\mathcal Y_m^{\rm sep}(\alpha)\bigr]
 =\mathcal Y_\infty^{\rm cond}(\alpha)
       -\mathcal Y_\infty^{\rm sep}(\alpha)
 \ge0.
 \label{eq:conditional-yield-gap}
\end{equation}
Solving the two smaller LPs therefore gives the exact limiting
yield loss from separate protection. This comparison applies
to every compatible polytope at every level
$\tau(\mathcal E)<\alpha<1$.
The separate-protection limit is proved in
\Cref{app:separate-limit}.

\subsection{When yield approaches the target proportion}
\label{sec:balanced}

We now consider a model in which the limiting guaranteed yield
equals the target proportion in the test population. This is the
largest possible yield, since a rule cannot select more targets
than the batch contains. We also bound the yield lost at a finite
batch size and identify the exact optimizer at the pooled
non-target rate.

Suppose all targets lie in $G=\{1,\ldots,L\}$, where $L\ge2$.
Each cell in $G$ contains the same fraction $s\in(0,1/L)$ of
the test population. The remaining cell, indexed by $L+1$,
contains only non-targets. Within $G$, the non-target probabilities
can vary in any way subject to their sum being a known
$\rho\in(0,1]$. Thus
\begin{equation}
 \begin{aligned}
 \boldsymbol\mu&=(s,\ldots,s,1-Ls)^\top,\\
 \mathcal E&=\left\{\boldsymbol\ell\in[0,1]^{L+1}:
       \sum_{i=1}^L\ell_i=\rho,\quad\ell_{L+1}=1\right\}.
 \end{aligned}
 \label{eq:symmetric-model}
\end{equation}
Because the cells in $G$ are equally frequent, their pooled
non-target rate is $\ell_G=\rho/L$. Every compatible population
therefore has the same target proportion
\[
 \pi_{\rm tar}=Ls(1-\ell_G).
\]
\Cref{app:fiber} gives a label-shift realization of this
compatible set.

In the smaller LP \eqref{eq:limiting-yield-lp}, the vector
$\bar{\mathbf r}=(s,\ldots,s,0)^\top$ is feasible whenever
$\alpha\ge\ell_G$ and gives yield $\pi_{\rm tar}$.
Since no feasible vector can give more, this LP's value is
$\mathcal Y_\infty^{\rm cond}(\alpha)=\pi_{\rm tar}$.
The next result bounds the difference between optimal guaranteed
yield and this value. At $\alpha=\ell_G$, it also gives the
exact optimal selected counts.

\begin{corollary}[Yield approaching the target proportion]
\label{cor:balanced}
In \eqref{eq:symmetric-model}, fix $\alpha\in[\ell_G,1)$.
For each batch size $m\ge1$, let $\psi_m^*$ be any optimal
rule from the conditional LP and define
$N_{\min}=\min_{1\le i\le L}N_i$.
\begin{enumerate}[leftmargin=*,label=(\roman*)]
\item \emph{Guaranteed yield.}
For every $m$,
\begin{equation}
 0\le\pi_{\rm tar}-\mathcal Y_m^{\rm cond}(\alpha)
 \le(1-\ell_G)L\sqrt{2s\log L/m}.
 \label{eq:balanced-lp-yield}
\end{equation}
In particular,
$\mathcal Y_m^{\rm cond}(\alpha)\to\pi_{\rm tar}$ as
$m\to\infty$.

\item \emph{Probability of nonempty selection.}
Every optimal rule satisfies
\begin{equation}
 \mathsf A(\psi_m^*)\ge
 \Prob(N_{\min}>0)
 =\sum_{j=0}^L(-1)^j\binom Lj(1-js)^m\longrightarrow1.
 \label{eq:balanced-activity}
\end{equation}
Activity and guaranteed yield are positive whenever $m\ge L$.

\item \emph{Exact solution at the pooled non-target rate.}
At $\alpha=\ell_G$, every optimal rule selects $N_{\min}$
candidates from each cell in $G$ and none from the background.
Its activity equals $\Prob(N_{\min}>0)$, and
\begin{equation}
 \mathcal Y_m^{\rm cond}(\ell_G)
 =(1-\ell_G)L\E N_{\min}/m.
 \label{eq:balanced-yield}
\end{equation}
\end{enumerate}
\end{corollary}

At $\alpha=\ell_G$, conditional validity forces equal selected
counts in $G$ and no selections from the background.
Every nonempty output then has conditional expected FDP
$\sum_{i=1}^L\ell_i/L=\ell_G$ under every compatible mixture.
Increasing the common selected count adds true discoveries in
every compatible population, so the conditional LP chooses
the largest available common count, $N_{\min}$.
For example, with seven candidates in one cell and four in the
other when $L=2$, it selects four from each cell.
Three candidates in the more populated cell remain unselected.

Unequal available counts therefore cause the yield loss at
$\alpha=\ell_G$. As batches grow, $N_i/m\to s$ in probability
for every cell in $G$, and hence $N_{\min}/m\to s$ in probability.
The lost yield per candidate vanishes. For fixed $L$, $s$,
and $\rho$, \eqref{eq:balanced-lp-yield} bounds this loss
by a quantity of order $m^{-1/2}$.
At larger error levels, the conditional LP may select unequal
numbers and achieve a smaller finite-batch loss.
The proof in \Cref{app:balanced} uses inclusion--exclusion for
activity and an exponential-moment bound for count shortfalls
\citep[Section~2.5]{BoucheronS2013book}.

Under separate protection, every cell in $G$ is assigned
non-target probability $\rho$, and the background is assigned
probability one. It therefore permits no nonempty selection
with conditional error control at any level $\alpha<\rho$.
For $\ell_G\le\alpha<\rho$, shared protection consequently
has activity approaching one and yield approaching
$\pi_{\rm tar}$, while separate protection always returns
nothing. Equal cell probabilities and the fixed sum in
\eqref{eq:symmetric-model} are assumptions of this particular
result. The general conclusions in the preceding subsections
do not require them.

\section{Numerical Examples}
\label{sec:evidence}

The numerical examples answer two questions. Does each nonempty
selection made by the LP satisfy the conditional expected-FDP
bound under every compatible mixture? How much activity and yield
does the optimized rule achieve while meeting that requirement?
Shared and separate protection use the same cells, information,
error level, and yield objective. Only the set used to check each
selection's error changes. All examples are constructed populations
with known observable distributions. Expectations are calculated
from finite sums, without parameter estimation or Monte Carlo sampling.

\subsection{The optimized selections and their performance}
\label{sec:conditional-example}

Take batch size $m=12$, cell probabilities
$\boldsymbol\mu=(0.18,0.32,0.50)^\top$, and the segment joining
\[
 \boldsymbol\ell^{(1)}=(0.05,0.65,0.95)^\top,
 \qquad
 \boldsymbol\ell^{(2)}=(0.55,0.08,0.95)^\top.
\]
Cell 1 is safer at the first endpoint; cell 2 is safer at the second.
Separate protection uses $(0.55,0.65,0.95)^\top$, which is not
compatible. \Cref{app:numerical-models} realizes the entire segment
by a four-class label-shift model.

At conditional error level $\alpha=0.35$, the LP considers 91
available-count vectors. Of the 6,188 feasible pairs of available
and selected counts, 286 remain after conditional screening,
including the empty selection in every state. The optimized rule
has activity $0.8980$ and guaranteed yield $0.2014$, or about
20.14 true discoveries per 100 candidates. The largest conditional
expected FDP over all compatible populations and nonempty outputs
is $0.35$. This is a bound for each output, not its FDR or pFDR.
The corresponding worst-case averages are $0.3122$ for FDR and
$0.3476$ for pFDR.

\Cref{tab:lp-decisions} shows decisions from the unique optimal
array of selected-count probabilities. Every available-count vector
is assigned one selected-count vector with probability one. The first batch
allows six selections from cell 1 and five from cell 2; the second
allows only five from each. Thus the optimized rule adapts the
selected proportions to the available counts. Randomization is
allowed in the optimization, but the unique LP solution here is
deterministic. This uniqueness concerns selected counts; candidate
indices within a cell can still be chosen by any permitted scheme.

\begin{table}[!htbp]
\centering\small
\caption{Decisions of the unique optimal count-based LP rule at $m=12$ and
$\alpha=0.35$. The last column is the largest conditional expected
FDP for that selected set over the two endpoints. Each nonempty
row must satisfy the bound separately. A dash indicates an empty selection.}
\label{tab:lp-decisions}
\begin{tabular}{@{}ccc@{}}
\toprule
Available counts $\mathbf n$ & Selected counts $\mathbf r$
 & \shortstack{Worst conditional\\expected FDP}\\
\midrule
$(6,5,1)$ & $(6,5,0)$ & $37/110\approx0.3364$\\
$(5,6,1)$ & $(5,5,0)$ & $0.3500$\\
$(7,3,2)$ & $(4,3,0)$ & $61/175\approx0.3486$\\
$(10,1,1)$ & $(1,1,0)$ & $0.3500$\\
$(0,9,3)$ & $(0,0,0)$ & ---\\
\bottomrule
\end{tabular}
\end{table}

The optimizer's activity has a direct explanation. A valid nonempty
selection needs both cells 1 and 2. Without cell 1, its error at
endpoint 1 is at least $0.65$; without cell 2, its error at endpoint
2 is at least $0.55$. Conversely, one from each is valid whenever
both cells are present. By \Cref{lem:program}, every optimal
conditional rule therefore has activity
\[
 \mathsf A_{12}^{\max}(0.35)
 =1-0.82^{12}-0.68^{12}+0.50^{12}=0.8980493\ldots.
\]
For instance, with available counts $(0,9,3)$, every nonempty
selection has conditional expected FDP at least $0.65$ at endpoint
1. The LP must return nothing on this batch. Making a selection
rare on that batch would not change its conditional expected error.
Separate protection permits no valid nonempty selection on any
batch, since even its safest cell has worst-case non-target
probability $0.55$.

The reported yield has an independent upper bound. At endpoint 1,
choose the admissible selection with the largest expected yield
separately for each available-count vector, then average over those
counts. This gives $0.2014324663$. No conditionally valid rule can
have a larger guaranteed yield, since its guarantee cannot exceed
its yield at this endpoint. The LP attains this bound. Exact
enumeration gives a unique maximizing selected-count vector in
every state. Because every state has positive probability, equality
forces those decisions in every state, proving uniqueness of the
optimal probability array.

The smaller LP \eqref{eq:limiting-yield-lp} gives
\[
 \mathcal Y_\infty^{\rm cond}(0.35)=0.2340,
 \qquad \bar{\mathbf r}^*=(0.18,0.18,0)^\top.
\]
This value is an upper bound at every batch size and the exact
large-batch limit. The batch LP at $m=12$ achieves $86.08\%$
of it. Separate protection has zero yield at every batch size,
so its limiting yield loss is $0.2340$ per candidate.

The yield gap can persist when both forms of protection permit
frequent selection. At $\alpha=0.60>\tau_{\rm rect}$, both
optimized activities tend to one, but the limiting yields are
$0.294857$ under shared protection and $0.234000$ under separate
protection. The difference is about $0.060857$ true discoveries
per candidate.

\subsection{The batch size needed for nonempty selection}

For this compatible set, the limiting shared threshold and the
separate-protection threshold are
\[
 \tau(\mathcal E)=\frac{707}{2140}\approx0.330374,
 \qquad \tau_{\rm rect}=0.55.
\]
The unique minimizing proportions are $(57/107,50/107,0)^\top$.
Exact integer enumeration at $m=12$ gives
\[
 \tau_{12}^{\rm cond}(\mathcal E)=\frac{37}{110}\approx0.336364,
\]
attained by selected counts $(6,5,0)$. By \Cref{thm:conditional-lp}, the LP has positive activity exactly when
$\alpha\ge37/110$ at this batch size. At the limiting threshold
$707/2140$, conditional validity requires the
unique minimizing proportions, hence at least 57 selections from
cell 1 and 50 from cell 2. Positive conditional activity first
becomes possible at $m=107$. Obtaining these counts can nevertheless be unlikely, so existence
alone does not imply high activity at that batch size.

\subsection{Optimized yield approaching its maximum}

Consider \eqref{eq:symmetric-model} with $L=2$, $s=0.10$,
$\rho=0.20$, and conditional level $\alpha=0.10$. The cell
probabilities are $(0.10,0.10,0.80)^\top$ and the compatible
non-target vectors are $(0.20t,0.20(1-t),1)^\top$ for
$0\le t\le1$. The target
proportion is $\pi_{\rm tar}=0.18$.

Here the conditional LP has a simple exact solution. A nonempty
selection with counts $(r_1,r_2,r_3)$ is valid exactly when
\[
 0.20\max\{r_1,r_2\}+r_3\le0.10(r_1+r_2+r_3),
\]
which is equivalent to
$0.10|r_1-r_2|+0.90r_3\le0$. Thus it must select equal numbers
from cells 1 and 2 and none from cell 3. Selecting as many such
pairs as possible maximizes yield in every compatible population.
\Cref{cor:balanced} therefore gives the exact LP solution
for this example at every batch size.

\begin{figure}[!htbp]
\centering
\includegraphics[width=.92\linewidth]{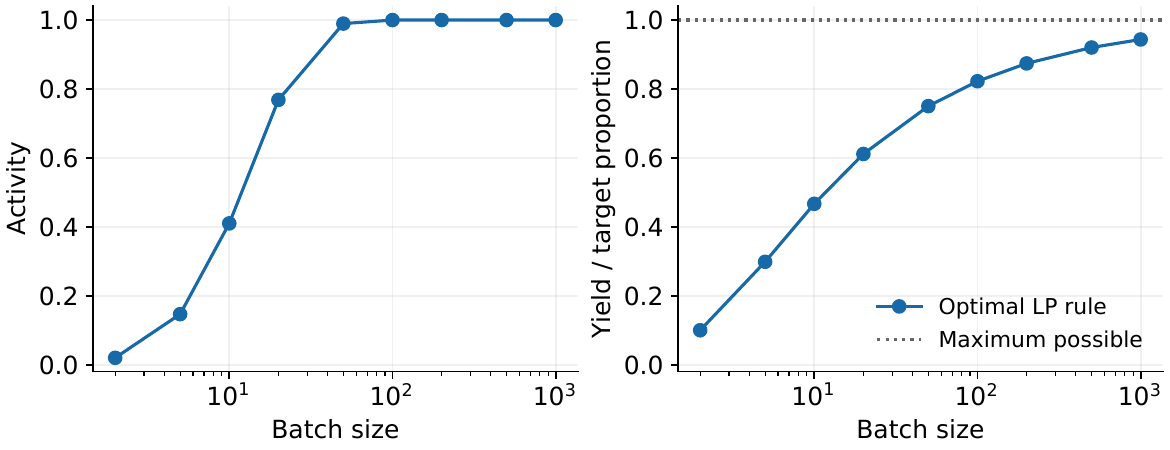}
\caption{The optimal conditional rule in the symmetric two-cell
model with a third all-non-target background cell, at level $0.10$.
Here the conditional LP reduces exactly to selecting the largest
possible equal numbers from the first two cells. Conditional expected FDP equals $0.10$ for every nonempty output
in every compatible population. The right panel
divides yield by its maximum possible value, $0.18$.}
\label{fig:balanced-numerics}
\end{figure}

\Cref{fig:balanced-numerics} shows activity and normalized yield
for batch sizes from 2 to 1,000. At $m=100$, activity is
$0.9999469$, while yield is $0.14805$, or $82.25\%$ of the
maximum $0.18$. At $m=1000$, normalized yield is about $94.36\%$.
The conditional expected FDP is already $0.10$ for every nonempty
output at every batch size. Increasing batch size improves activity
and yield while retaining this same guarantee. Frequent nonempty
selection can occur well before yield is close to its maximum.
The remaining loss comes from unequal available counts, which
leave candidates unselected in the more populated cell. Separate conditional protection at this level
returns nothing at every batch size.

The calculations use activity $1-2(1-s)^m+(1-2s)^m$ and the
binomial distributions $M=N_1+N_2\sim\operatorname{Bin}(m,2s)$
and $N_1\mid M=k\sim\operatorname{Bin}(k,1/2)$ to evaluate
$\E\min\{N_1,N_2\}$. Normalized yield is the ratio of expected
true discoveries to the expected number of targets in a batch,
not the average within-batch fraction of targets selected.

\subsection{When the two forms of protection agree}
\label{sec:agreement-example}

Keep $m=12$ and $\boldsymbol\mu=(0.18,0.32,0.50)^\top$, but
replace the segment's endpoints by
\[
 (0.05,0.10,0.95)^\top,\qquad (0.20,0.40,0.95)^\top.
\]
The second endpoint attains every cell maximum. Shared and separate
protection therefore permit exactly the same selections and have
the same optimal guaranteed yield under conditional control (\Cref{rem:dominating-world}). The compatible set is
not a singleton, so this example also shows why partial identification
alone does not ensure a gain. At conditional level $0.35$, both LPs
give guaranteed yield $0.2958$ and activity $0.9076$. Their common
limiting yield is $4043/12000\approx0.336917$, attained in the
smaller LP at $\bar{\mathbf r}^*=(0.18,0.32,11/600)^\top$. The batch
yield is $87.81\%$ of this limit. \Cref{app:numerical-models}
gives the label-shift realization.

All LPs use SciPy's HiGHS interface. Conditional admissibility is
checked with rational arithmetic, and reported activity is checked
using \eqref{eq:max-activity}. For the example in
\Cref{sec:conditional-example}, we check that the displayed count
decisions are unique and that their guaranteed yield attains the
endpoint upper bound. We compute the large-batch yields using the
smaller LP in \eqref{eq:limiting-yield-lp} and its separate-protection
counterpart, checking that each objective value agrees with its
dual value to numerical precision.
Benchmark comparisons under FDR and pFDR control alone appear in
\Cref{app:average-criteria,app:oracle-comparison,app:fdr-numerics}.
The numerical examples are constructed populations designed to
isolate the effect of the shared restrictions.
They do not establish how often those restrictions improve selection
on real screening data.

\section{Discussion and Conclusion}
\label{sec:discussion}

Robust selection here requires an expected-FDP bound that remains
valid after observing the batch's cell indices and selected set,
under every compatible mixture. FDR and pFDR control follow by
averaging, but alone would permit some outputs with larger
conditional expected error. The LP maximizes guaranteed yield
subject to the stronger requirement. Shared protection can retain
useful selections that separate cellwise worst cases exclude,
without weakening the bound on any output. The exact limiting
yield quantifies this benefit, while the finite-batch results show
how available counts limit selection. The benefit depends on the
restrictions linking cell probabilities and vanishes when one
mixture attains all cell maxima. These conclusions assume known
observable distributions and a fixed partition. Finite-data
certification, computation for larger batches and partitions, and
evaluation on real screening data remain needed for practical use.
Plug-in estimates alone do not preserve the conditional guarantee.

\bibliographystyle{plainnat}
\bibliography{sjc}

\clearpage
\appendix
\crefalias{section}{appendix}
\crefalias{subsection}{appendix}

\section{Proofs of Theorem~\ref{thm:conditional-lp} and Corollary~\ref{cor:optimized}}
\label{app:conditional-proofs}

\subsection{Proof of Theorem~\ref{thm:conditional-lp}}

\begin{proof}
Every nonempty selected-count vector allowed by the LP has integer
entries and total at most $m$. Its worst conditional error is
therefore at least $\tau_m^{\rm cond}(\mathcal E)$. If
$\alpha<\tau_m^{\rm cond}(\mathcal E)$, every admissible set
$\Acal_\alpha^{\rm cond}(\mathbf n)$ contains only $\mathbf0$.
Conversely, if $\alpha\ge\tau_m^{\rm cond}(\mathcal E)$, a
minimizer $\mathbf r$ in \eqref{eq:conditional-threshold} is
admissible whenever $\mathbf N\ge\mathbf r$. This event has
positive probability because $\mathbf1^\top\mathbf r\le m$
and every cell has positive probability. Hence
$\mathsf A_m^{\max}(\alpha)>0$, and \Cref{lem:program} gives
\eqref{eq:lp-threshold} for every optimizer.

As $m$ increases, the feasible proportions in
\eqref{eq:conditional-threshold} form nested sets whose union
is the rational vectors in $\Delta_d$. Because
$\boldsymbol\ell\in[0,1]^d$,
\[
 |\sigma_{\mathcal E}(\mathbf w)-\sigma_{\mathcal E}(\mathbf w')|
 \le\|\mathbf w-\mathbf w'\|_1.
\]
The finite-batch minimizations use only these rational vectors,
whereas \eqref{eq:precision-floor} allows every real vector in
$\Delta_d$. Continuity and density of the rational vectors imply
that $\tau_m^{\rm cond}(\mathcal E)$ is nonincreasing and
converges to $\tau(\mathcal E)$. Equality at a finite $m$
supplies a rational minimizer of the unrestricted problem and
persists for larger $m$. Conversely, a rational minimizer can be
expressed as integer counts divided by their sum, giving equality
once $m$ reaches that sum. If the vertices of $\mathcal E$ are rational, the LP
\[
 \min b\quad\text{subject to}\quad
 \mathbf w\in\Delta_d,\quad 0\le b\le1,\quad
 (\boldsymbol\ell^{(j)})^\top\mathbf w\le b
 \quad(j=1,\ldots,n_{\rm v})
\]
has a nonempty compact feasible polytope with rational coefficients.
It has an optimal vertex with rational coordinates, hence a
rational minimizing $\mathbf w$.

If $\alpha>\tau$, continuity gives a fixed rational
$\mathbf w$ with $\sigma_{\mathcal E}(\mathbf w)<\alpha$.
At $\alpha=\tau$, use a rational minimizer if one exists.
Multiplying by a common denominator gives a fixed nonzero integer
vector $\mathbf r$ with these proportions. It is an admissible
LP selection whenever $\mathbf N\ge\mathbf r$. Therefore,
\[
 \mathsf A(\psi_m^*)=\mathsf A_m^{\max}(\alpha)
 \ge\Prob(\mathbf N\ge\mathbf r)\longrightarrow1,
\]
since $N_c/m\to\mu_c>0$ in probability for every cell.
Without a rational minimizer, $\tau_m^{\rm cond}>\tau$ for
every finite $m$, so activity at $\alpha=\tau$ is zero by
\eqref{eq:lp-threshold}.
\end{proof}

\subsection{Proof of Corollary~\ref{cor:optimized}}

\begin{proof}
For any conditionally valid rule, set $\bar{\mathbf r}=\E\mathbf R/m$.
Because $\mathbf0\le\mathbf R\le\mathbf N$ and
$\E\mathbf N/m=\boldsymbol\mu$, we have
$\mathbf0\le\bar{\mathbf r}\le\boldsymbol\mu$. Every selected-count
vector, including zero, satisfies
$\mathbf R^\top(\boldsymbol\ell^{(j)}-\alpha\mathbf1)\le0$.
Averaging gives the error constraints in
\eqref{eq:limiting-yield-lp}. Its vertex yields are exactly
$\bar{\mathbf r}^\top(\mathbf1-\boldsymbol\ell^{(j)})$. The batch
LP's guaranteed yield therefore cannot exceed this program's value.

For any nonzero feasible $\bar{\mathbf r}$, let
$t=\mathbf1^\top\bar{\mathbf r}$ and $\mathbf w=\bar{\mathbf r}/t$.
Feasibility is equivalent to
$\sigma_{\mathcal E}(\mathbf w)\le\alpha$ and
$0<t\le\kappa(\mathbf w)$. Its guaranteed yield is
$t[1-\sigma_{\mathcal E}(\mathbf w)]$. Since $\alpha<1$,
this is maximized along each feasible direction at
$t=\kappa(\mathbf w)$, proving \eqref{eq:lp-yield-bound}.
If no direction is feasible, $\bar{\mathbf r}=\mathbf0$ is the only
feasible point and both values are zero.

We next give a lower bound for any rational feasible
$\mathbf w$. Choose an integer $h\ge1$ such that $h\mathbf w$
has integer entries, and fix $0<\eta<\kappa(\mathbf w)\le1$.
For sufficiently large $m$, the selected counts
\[
 \mathbf r^{(m)}=h\left\lfloor\frac{m\eta}{h}\right\rfloor\mathbf w
\]
are nonempty and meet the conditional error bound. Their total is
$h\lfloor m\eta/h\rfloor\le m\eta<m$, so they fit within a batch
of size $m$. Their positive entries satisfy
$r_c^{(m)}/m\to\eta w_c<\mu_c$, so
$\Prob(\mathbf N\ge\mathbf r^{(m)})\to1$. In each state
containing these counts, use their admissible LP column; use
the zero-selection column elsewhere. Assigning probability one
to these columns certifies the feasible objective value
\[
 \Prob(\mathbf N\ge\mathbf r^{(m)})
 \frac{\mathbf1^\top\mathbf r^{(m)}}m
       [1-\sigma_{\mathcal E}(\mathbf w)].
\]
Taking the lower limit, then letting
$\eta\uparrow\kappa(\mathbf w)$, gives
\[
 \liminf_{m\to\infty}\mathcal Y_m^{\rm cond}(\alpha)
 \ge\kappa(\mathbf w)[1-\sigma_{\mathcal E}(\mathbf w)]
 \quad\text{for every rational feasible }\mathbf w.
\]

Suppose $\alpha>\tau(\mathcal E)$. There is a vector
$\mathbf w_0\in\Delta_d$ with
$\sigma_{\mathcal E}(\mathbf w_0)<\alpha$. Mixing any feasible
$\mathbf w$ with an arbitrarily small positive amount of
$\mathbf w_0$ makes the error inequality strict by convexity.
Continuity then permits a rational approximation in $\Delta_d$
that remains feasible. Rational feasible vectors are therefore
dense in the feasible set. Both $\sigma_{\mathcal E}$ and
$\kappa(\mathbf w)=(\max_c w_c/\mu_c)^{-1}$ are continuous.
Applying the preceding lower bound to rational vectors approaching
a maximizing direction proves \eqref{eq:lp-yield-limit}.

If the vertices of $\mathcal E$ are rational, the LP in the
proof of \Cref{thm:conditional-lp} shows that
$\tau(\mathcal E)$ is rational. At
$\alpha=\tau(\mathcal E)$, the feasible directions form a
nonempty rational polytope, whose rational points are dense.
The same argument proves convergence at this boundary.
For $\alpha<\tau(\mathcal E)$, there is no feasible direction,
so both yields are zero.
\end{proof}

\subsection{The separate-protection limit and yield gap}
\label{app:separate-limit}

The finite-batch upper bound follows by the same averaging
argument for $\bar{\mathbf r}=\E\mathbf R/m$, the expected selected
counts per candidate. Separate protection replaces the error
vertices by $\bar{\boldsymbol\ell}$, the vector of cellwise maximum
non-target probabilities. The radial representation is
\[
 \mathcal Y_\infty^{\rm sep}(\alpha)
 =\max_{\substack{\mathbf w\in\Delta_d\\
                   \mathbf w^\top\bar{\boldsymbol\ell}\le\alpha}}
       \kappa(\mathbf w)[1-\sigma_{\mathcal E}(\mathbf w)],
\]
with value zero for an empty feasible set. For
$\alpha>\tau_{\rm rect}$, mixing toward a cell attaining
$\min_c\bar\ell_c$ gives strict feasibility. Rational
approximation and the same integer-count LP columns prove
convergence while retaining yield over $\mathcal E$.
For $\alpha<\tau_{\rm rect}$, both yields are zero.

At $\alpha=\tau_{\rm rect}$, let
$I=\{c:\bar\ell_c=\alpha\}$. The error constraint forces
$\bar r_c=0$ outside $I$. Within $I$, every vertex yield coefficient
is at least $1-\alpha>0$, so the small LP is maximized at
$\bar r_c=\mu_c$. The batch LP similarly selects all available
candidates in $I$ and none outside it. Thus, at this boundary,
the finite-batch and limiting yields agree for every $m$ and equal
\[
 \min_j\sum_{c\in I}\mu_c(1-\ell_c^{(j)}).
\]
This proves the separate-protection convergence at all levels.
Subtracting the two limits proves \eqref{eq:conditional-yield-gap};
nonnegativity follows from inclusion of the feasible sets.
Whenever $\alpha\ge\tau_{\rm rect}$, a cell attaining the minimum
provides a valid selection as soon as it appears. The argument of
\Cref{lem:program} applies to the separately protected optimizer
as well, so its activity tends to one.

\section{Proof of Corollary~\ref{cor:balanced}: Maximum Yield in the Symmetric Model}
\label{app:balanced}

\begin{proof}
At $\alpha=\rho/L$, a nonempty selected-count vector is
admissible exactly when
\[
 \rho\bigl(L\max_{i\le L}r_i-\sum_{i\le L}r_i\bigr)
       +(L-\rho)r_{L+1}\le0.
\]
Both terms are nonnegative and $L-\rho>0$. Thus admissibility
is equivalent to $r_{L+1}=0$ and equal $r_i$ for $i\le L$.
Increasing their common value by one raises expected true
discoveries by $L-\rho>0$ in every compatible population.
Consequently, in every available-count state, each LP optimizer
places probability one on the largest possible common count,
$N_{\min}$. This proves
\[
 \mathsf A_m^{\max}(\ell_G)=\Prob(N_{\min}>0),\qquad
 \mathcal Y_m^{\rm cond}(\ell_G)
 =(1-\ell_G)L\E N_{\min}/m.
\]
For $\alpha\ge\ell_G$, the admissible sets only enlarge.
Hence the LP's maximum activity and optimal yield are at least
their values at $\ell_G$, while yield cannot exceed the target
proportion $\pi_{\rm tar}$.

Any specified $j$ cells of $G$ are absent with probability
$(1-js)^m$. Inclusion--exclusion therefore gives the probability
in \eqref{eq:balanced-activity}. It is positive for $m\ge L$,
and $\Prob(N_{\min}=0)\le L(1-s)^m\to0$.

To bound the yield shortfall, use
$N_i\sim\operatorname{Bin}(m,s)$. For $u>0$,
\[
 \E e^{u(ms-N_i)}
 =e^{ums}(1-s+se^{-u})^m
 \le e^{ms(u+e^{-u}-1)}
 \le e^{msu^2/2},
\]
using $\log(1+v)\le v$ and $e^{-u}\le1-u+u^2/2$.
Jensen's inequality and
$e^{u\max_i x_i}\le\sum_i e^{ux_i}$ give
\[
 ms-\E N_{\min}
 \le\frac1u\log\!\left(\sum_{i=1}^L\E e^{u(ms-N_i)}\right)
 \le\frac{\log L}{u}+\frac{msu}{2}.
\]
Taking $u=\sqrt{2\log L/(ms)}$ bounds the shortfall by
$\sqrt{2ms\log L}$. Since
$\mathcal Y_m^{\rm cond}(\alpha)\ge
\mathcal Y_m^{\rm cond}(\ell_G)$, multiplication by
$(1-\ell_G)L/m$ proves \eqref{eq:balanced-lp-yield}.
The argument does not require independent cell counts.

Under separate protection, each cell in $G$ has maximum
non-target probability $\rho$ and the background has probability
one. Every nonempty selection therefore has worst-case conditional
error at least $\rho$, proving impossibility when $\alpha<\rho$.
\end{proof}

\section{Label-Shift Constructions for the Models}
\label{app:labelshift-models}

The introduction, the symmetric model in \Cref{sec:balanced},
and the numerical examples in \Cref{sec:evidence} specify sets
of cell non-target probabilities directly. We construct label-shift
populations whose entire compatible posterior sets are exactly
those sets. This verifies that the examples account for every
compatible mixture, not only the displayed populations.

\subsection{Cells with a fixed pooled non-target rate}
\label{app:fiber}

Let $G=\{1,\ldots,L\}$ with $L\ge2$, and let cell $i\in G$
have probability $s_i>0$, with $\mu_G=\sum_i s_i<1$.
Let $\pi_G$ be the probability of being both in $G$ and a
non-target, with $0<\pi_G\le\min_i s_i$, and let
$\Delta_L=\{\mathbf t\in\mathbb R^L:\mathbf t\ge0,
\ \mathbf1^\top\mathbf t=1\}$.
We construct a model with cell probabilities and compatible posteriors
\begin{equation}
 \boldsymbol\mu=(s_1,\ldots,s_L,1-\mu_G)^\top,\qquad
 \ell_i(\mathbf t)=\frac{\pi_Gt_i}{s_i},\qquad
 \ell_\star(\mathbf t)=1,\qquad\mathbf t\in\Delta_L.
 \label{eq:sharp-fiber}
\end{equation}
Here $\star$ is the background cell, and $t_i$ is the fraction of
non-target mass within $G$ allocated to cell $i$. The flat population
occurs at $t_i=s_i/\mu_G$. We now construct a label-shift model
whose entire posterior set is \eqref{eq:sharp-fiber}.

For general cell probabilities $s_i$, put
$\pi_0=1-\mu_G+\pi_G$ and $\omega=\pi_G/\pi_0\in(0,1)$.
For each cell $i\in G$, create a target class $k_{i,1}$ and
a non-target class $k_{i,0}$. Denote column $k$ of
$\boldsymbol\Gamma$ by $\boldsymbol\Gamma_k$, and set
\[
 \boldsymbol\Gamma_{k_{i,1}}=\mathbf e_i,\qquad
 \boldsymbol\Gamma_{k_{i,0}}
   =\omega\mathbf e_i+(1-\omega)\mathbf e_\star.
\]
Here $\mathbf e_i$ and $\mathbf e_\star$ are coordinate vectors
in $\mathbb R^{L+1}$, putting probability one on cell $i$ and the
background cell, respectively. The value $\pi_0$ is the total
non-target proportion, and $\omega$ is the fraction of each
non-target class that lies in $G$.
Any strictly positive source class proportions are admissible.
The test background equation is
$(1-\omega)\sum_i\lambda_{k_{i,0}}=1-\mu_G$,
which forces $\sum_i\lambda_{k_{i,0}}=\pi_0$.
The remaining cell equations then give
\[
 \lambda_{k_{i,0}}=\pi_0t_i,\qquad
 \lambda_{k_{i,1}}=s_i-\pi_Gt_i,\qquad
 \mathbf t\in\Delta_L.
\]
Conversely, these weights are nonnegative for every
$\mathbf t\in\Delta_L$ because $\pi_G\le\min_i s_i$.
They sum to one and satisfy all mixture equations.
The resulting non-target probabilities are exactly
\eqref{eq:sharp-fiber}, including the flat vector at
$t_i=s_i/\mu_G$.

Taking $s_i=s$ and $\pi_G=\rho s$ gives
\eqref{eq:symmetric-model}. Its pooled non-target rate is
$\ell_G=\pi_G/\mu_G=\rho/L$. This includes the model used in
the introductory example.

\subsection{The numerical segments}
\label{app:numerical-models}

For the segment examples in
\Cref{sec:conditional-example,sec:agreement-example}, we construct
a four-class label-shift model and show that its entire posterior
set is the segment joining those endpoints.
This requires both that the endpoints are compatible and that
no additional compatible posterior lies outside the segment.

For endpoints $\boldsymbol\ell^{(1)}$ and
$\boldsymbol\ell^{(2)}$, let
$\nu_j=\sum_c\mu_c\ell_c^{(j)}\in(0,1)$ be the total
non-target proportion at endpoint $j$.
Create a non-target class $k_{j,0}$ and a target class
$k_{j,1}$ for each endpoint, with columns
\[
 \Gamma_{c,k_{j,0}}=\frac{\mu_c\ell_c^{(j)}}{\nu_j},
 \qquad
 \Gamma_{c,k_{j,1}}
   =\frac{\mu_c(1-\ell_c^{(j)})}{1-\nu_j}.
\]
Each column is a probability vector. Any strictly positive
source class proportions therefore define a valid source population.
Let $\boldsymbol\lambda^{[j]}$ put test proportions
$(\nu_j,1-\nu_j)$ on the pair $(k_{j,0},k_{j,1})$ and zero
on the other pair. Direct substitution gives
$\boldsymbol\Gamma\boldsymbol\lambda^{[j]}=\boldsymbol\mu$
and posterior $\boldsymbol\ell^{(j)}$.

To characterize every compatible mixture, observe that the
columns of $\boldsymbol\Gamma$ span the same space as
\[
 \boldsymbol\mu,\qquad
 \diag(\boldsymbol\mu)\boldsymbol\ell^{(1)},\qquad
 \diag(\boldsymbol\mu)\boldsymbol\ell^{(2)}.
\]
Here $\diag(\boldsymbol\mu)$ is the diagonal matrix with
entries $\mu_1,\ldots,\mu_d$. Because every $\mu_c>0$, these
vectors are linearly independent
exactly when $[\mathbf1,\boldsymbol\ell^{(1)},
\boldsymbol\ell^{(2)}]$ is nonsingular.
Its determinant is $663/1000$ for the first example and
$-57/400$ for the example where the two protections agree.
Thus $\boldsymbol\Gamma$ has rank three and a one-dimensional
null space, spanned by
$\boldsymbol\lambda^{[2]}-\boldsymbol\lambda^{[1]}$.
Every solution of the mixture equation consequently has the form
\[
 \boldsymbol\lambda
 =(1-t)\boldsymbol\lambda^{[1]}
       +t\boldsymbol\lambda^{[2]}.
\]
The two class pairs have disjoint supports and strictly positive
within-pair proportions. Nonnegativity of $\boldsymbol\lambda$
is therefore equivalent to $0\le t\le1$.
Since $\boldsymbol\ell=\mathbf B\boldsymbol\lambda$ is linear
in the mixture, $\mathcal E$ is exactly the specified segment.
Consequently, checking a selection's conditional expected FDP at
both endpoints checks it under every compatible label-shift mixture.
The examples' guarantees therefore cover the full compatible set.

\section{Identification and Worst-Case Evaluation of Selection Error}
\label{app:risk-geometry}

Worst-case error can be evaluated by an LP over compatible class
mixtures, without enumerating the vertices of $\mathcal E$. We
formulate this calculation for a fixed rule's FDR and then apply
it to the conditional expected FDP of one nonempty selection.
We also characterize when the rule's FDR is the same under every
compatible mixture.

For a fixed rule, let $\mathbf d_{\rm F}$ have entries
$d_{\rm F}(c)=\E[R_c/(R\vee1)]$, averaging over test batches
and the rule's randomization. These are the average fractions
selected from each cell, with empty outputs contributing zero.
Averaging \eqref{eq:conditional-identity} gives
$\FDR_{\boldsymbol\ell}=\mathbf d_{\rm F}^\top\boldsymbol\ell$.

\begin{remark}[FDR identification and worst-case evaluation]
\label{rem:geometry}
A rule's FDR is identified exactly when
its selection weights give the same weighted non-target probability
under every compatible mixture. Equivalently,
\begin{equation}
 \mathbf d_{\rm F}^\top\mathbf B
       (\boldsymbol\lambda-\boldsymbol\lambda')=0
 \quad\text{for all }
       \boldsymbol\lambda,\boldsymbol\lambda'\in\Lambda.
 \label{eq:policy-id}
\end{equation}
If $\Lambda$ contains a strictly positive vector
$\boldsymbol\lambda^0$, then
$\operatorname{span}(\Lambda-\Lambda)=\ker\boldsymbol\Gamma$.
Every compatible difference lies in this kernel. Conversely, for
any $\mathbf h\in\ker\boldsymbol\Gamma$, the vectors
$\boldsymbol\lambda^0\pm\varepsilon\mathbf h$ remain compatible
for sufficiently small $\varepsilon>0$.
Thus identification is equivalent to
$\mathbf B^\top\mathbf d_{\rm F}\in\operatorname{row}(\boldsymbol\Gamma)$,
where $\operatorname{row}(\boldsymbol\Gamma)$ denotes its row space.
Without strict positivity, this row-space condition remains
sufficient but need not be necessary.

Whether or not FDR is identified, its worst-case value can be
computed by the primal--dual LP pair
\citep[Chapter~5]{BoydS2004book},
\begin{equation}
 \begin{aligned}
 \max_{\boldsymbol\lambda\ge0:\,
       \boldsymbol\Gamma\boldsymbol\lambda=\boldsymbol\mu}
       (\mathbf B^\top\mathbf d_{\rm F})^\top\boldsymbol\lambda
 &=\min_{\substack{\mathbf u\in\R^d:\\
       \boldsymbol\Gamma^\top\mathbf u\ge\mathbf B^\top\mathbf d_{\rm F}}}
       \boldsymbol\mu^\top\mathbf u.
 \end{aligned}
 \label{eq:risk-dual}
\end{equation}
The primal is feasible and bounded because $\Lambda$ is nonempty
and compact. LP strong duality gives equality and attainment on
both sides. The dual vector $\mathbf u$ has no sign restriction.
In particular, if
$\mathbf B^\top\mathbf d_{\rm F}=\boldsymbol\Gamma^\top\mathbf u$,
the FDR is identified as $\boldsymbol\mu^\top\mathbf u$.
\end{remark}

The same worst-case LP can check one nonempty selected-count
vector. Replacing $\mathbf d_{\rm F}$ by
$\mathbf r/(\mathbf1^\top\mathbf r)$ in \eqref{eq:risk-dual}
gives that selection's largest conditional expected FDP over the
compatible mixtures. Comparing this value with $\alpha$ implements
the shared validity check in \eqref{eq:valid-selection} and determines
whether the selection is allowed in the conditional LP. Identification
of a rule's average FDR alone does not bound the conditional expected
FDP of each of its nonempty outputs.

\section{Comparisons under FDR and pFDR Control}
\label{app:average-criteria}

For comparison with the main conditional LP, we optimize rules
under FDR or pFDR control alone. These constraints average error
over outputs instead of bounding it for each observed cell
configuration and nonempty selected set. The information and
guaranteed-yield objective remain the same. The resulting benchmarks
show how much yield can be gained by weakening the error guarantee.
We first derive the averages and their LP constraints, then show
that the limiting conditional threshold $\tau(\mathcal E)$ is
the pFDR threshold at every batch size.

\subsection{Averaging over the rule's selections}
\label{sec:selection-weights}

As in \Cref{sec:batch-lp},
$b_{\boldsymbol\mu}(\mathbf n)\psi_{\mathbf n,\mathbf r}$
is the probability of observing available counts $\mathbf n$
and then selecting $\mathbf r$. Two different averages determine
FDR and yield,
\begin{equation}
 d_{\rm F}(c)=\E\!\left[\frac{R_c}{R\vee1}\right],\qquad
 \bar r_c=\E\!\left[\frac{R_c}{m}\right].
 \label{eq:exposure}
\end{equation}
Write $\mathbf d_{\rm F}=(d_{\rm F}(1),\ldots,d_{\rm F}(d))^\top$.
The subscript $\rm F$ indicates weights for FDR.
Each $d_{\rm F}(c)$ averages the selected fraction from cell $c$,
counting empty outputs as zero. The vector $\bar{\mathbf r}$ is the
expected selected-count vector per test candidate already defined
in \Cref{sec:optimized-guarantees}. For example, if three
candidates are selected from a batch of ten, two from cell 1 and
one from cell 2, their contributions to these two averages are
$(2/3,1/3)$ and $(2/10,1/10)$, respectively. The expectation in
$d_{\rm F}(c)$ is a mean of fractions, not a ratio of expected counts.

These quantities are determined by the selection probabilities.
For example,
\[
 d_{\rm F}(c)=\sum_{\mathbf n}b_{\boldsymbol\mu}(\mathbf n)
       \sum_{0\le\mathbf r\le\mathbf n}\psi_{\mathbf n,\mathbf r}
       \frac{r_c}{(\mathbf1^\top\mathbf r)\vee1},
\]
and replacing the last fraction by $r_c/m$ gives $\bar r_c$.
The outer sum runs over nonnegative integer counts totaling $m$.
The weights are the same in every compatible population and satisfy
\[
 \mathbf1^\top\mathbf d_{\rm F}=\mathsf A,\qquad
 \mathbf1^\top\bar{\mathbf r}=\E R/m.
\]
Averaging \eqref{eq:conditional-identity} and the corresponding
expected true-discovery count yields
\begin{equation}
 \FDR_{\boldsymbol\ell}=\mathbf d_{\rm F}^\top\boldsymbol\ell,
 \qquad
 \Yield_{\boldsymbol\ell}=\bar{\mathbf r}^\top(\mathbf1-\boldsymbol\ell).
 \label{eq:linear-risk}
\end{equation}
For a fixed rule, both are affine in $\boldsymbol\ell$. For a fixed
population, both are linear in $\boldsymbol\psi$. The latter fact
makes the optimization a finite LP. The conditional error requirement
itself is checked before averaging, for each possible nonempty
selected-count vector.

\Cref{app:risk-geometry} records when a fixed rule's FDR is
identified and how to evaluate its worst-case FDR by a linear
program over compatible mixtures.

Two comparisons must be distinguished. Replacing conditional
control by FDR or pFDR weakens the guarantee. Replacing the shared
set by a rectangle enlarges the uncertainty used in the error
check. For a fixed rule, the following inequality describes how
worst-case evaluation interacts with averaging:
\begin{equation}
 \sup_{\boldsymbol\ell\in\mathcal E}
       \E\!\left[\frac{\mathbf R^\top\boldsymbol\ell}{R\vee1}\right]
 \le\E\!\left[\sup_{\boldsymbol\ell\in\mathcal E}
       \frac{\mathbf R^\top\boldsymbol\ell}{R\vee1}\right]
 \le\E\!\left[\frac{\mathbf R^\top\bar{\boldsymbol\ell}}{R\vee1}\right].
 \label{eq:hierarchy}
\end{equation}
The left side takes the worst compatible mixture after averaging
over outputs. The middle expression finds the worst compatible
mixture for each output before averaging. The maximizing mixture
may differ between outputs, although the true population is fixed.
The right side uses every cell's maximum together. All three are
averages. Bounding the middle expression alone would still not
give conditional control, which bounds each nonempty output's
worst conditional expected FDP separately.

\subsection{FDR and pFDR as alternative constraints}
\label{sec:average-lps}

For comparison, the same count representation optimizes under
FDR or pFDR control. Restore all feasible selections
$\Acal(\mathbf n)$ in the probability constraints of
\eqref{eq:program}, and use that set in the sums
\eqref{eq:rule-averages}. Define the corresponding FDR by
\[
 \FDR_j(\boldsymbol\psi)=\sum_{\mathbf n\in\Ncal_m}b_{\boldsymbol\mu}(\mathbf n)
 \sum_{\mathbf r\in\Acal(\mathbf n)}\psi_{\mathbf n,\mathbf r}\fdp_j(\mathbf r).
\]
Then impose, respectively,
\begin{equation}
 \FDR_j(\boldsymbol\psi)\le\alpha
 \quad\text{or}\quad
 \FDR_j(\boldsymbol\psi)\le\alpha\mathsf A(\boldsymbol\psi),
 \qquad j=1,\ldots,n_{\rm v}.
 \label{eq:program-pfdr}
\end{equation}
Both are linear constraints. The latter is pFDR control at positive
activity and admits the always-empty fallback. An optional minimum
activity can be added to either program. The count representation
and compactness argument in \Cref{lem:program} give exact optimization
also for these alternatives, whenever feasible.

The difference is where error is checked. The main LP first
excludes every nonempty $\mathbf r$ with
$\max_j\fdp_j(\mathbf r)>\alpha$. The programs in this appendix
allow such selections if their averaged error meets
\eqref{eq:program-pfdr}. Their optimal yield can therefore be larger,
but their solutions need not satisfy conditional error control. For separate protection, replace the
conditional check in \eqref{eq:conditional-actions} by
$\mathbf r^\top\bar{\boldsymbol\ell}\le\alpha\mathbf1^\top\mathbf r$;
for FDR or pFDR, impose the corresponding error constraint at
$\bar{\boldsymbol\ell}$. In all cases, keep the yield constraints
over the original vertices of $\mathcal E$.

\subsection{The pFDR feasibility threshold}
\label{sec:pfdr-floor}
\label{app:precision-floor}

For a positive-activity rule, normalize the FDR weights by
\[
 \mathbf d_{\rm F}^+=\frac{\mathbf d_{\rm F}}{\mathsf A},
 \qquad
 d_{\rm F}^+(c)
 =\E\!\left[\frac{R_c}{R}\,\middle|\,R>0\right].
\]
This is the average fraction of selected candidates from cell $c$
among nonempty outputs. These weights belong to $\Delta_d$, and
\eqref{eq:linear-risk} gives
$\pFDR_{\boldsymbol\ell}=(\mathbf d_{\rm F}^+)^\top\boldsymbol\ell$.
These are averages of within-output fractions. They generally
differ from $\bar{\mathbf r}/(\mathbf1^\top\bar{\mathbf r})$, which divides
expected counts by their expected total. For example, equally likely
outputs with counts $(1,0)^\top$ and $(0,2)^\top$ give
$\mathbf d_{\rm F}^+=(1/2,1/2)^\top$ but
$\bar{\mathbf r}/(\mathbf1^\top\bar{\mathbf r})=(1/3,2/3)^\top$.
The weights $\mathbf d_{\rm F}^+$ may have arbitrary real entries,
although the fractions in each finite nonempty output are rational. The following benchmark
combines this identity with Sion's minimax theorem
\citep{SionM1958pjm} and a direct feasibility argument for the
pFDR constraints.

\begin{proposition}[The pFDR benchmark]
\label{prop:precision-floor}
Suppose $\mathcal E\subseteq[0,1]^d$ is nonempty, compact, and
convex, and let $\boldsymbol\mu\in\Delta_d$ with $\mu_c>0$
for every cell. For every batch size $m\ge1$,
a rule with positive activity controls pFDR under every compatible
population at level $\alpha$ if and only if
$\alpha\ge\tau(\mathcal E)$. Moreover,
\[
 \tau(\mathcal E)
 =\max_{\boldsymbol\ell\in\mathcal E}\min_c\ell_c.
\]
For separate protection the threshold is
$\tau_{\rm rect}=\min_c\bar\ell_c$.
\end{proposition}

\begin{proof}
For any positive-activity rule,
$\mathbf d_{\rm F}^+=\mathbf d_{\rm F}/\mathsf A$ belongs to $\Delta_d$.
Therefore,
\[
 \sup_{\boldsymbol\ell\in\mathcal E}\pFDR_{\boldsymbol\ell}
 =\sup_{\boldsymbol\ell\in\mathcal E}
       (\mathbf d_{\rm F}^+)^\top\boldsymbol\ell
 \ge\tau(\mathcal E).
\]
The function $\mathbf w^\top\boldsymbol\ell$ is continuous and
bilinear on the nonempty compact convex sets $\Delta_d$ and
$\mathcal E$. Sion's minimax theorem gives
\[
 \min_{\mathbf w\in\Delta_d}
       \max_{\boldsymbol\ell\in\mathcal E}
       \mathbf w^\top\boldsymbol\ell
 =\max_{\boldsymbol\ell\in\mathcal E}
       \min_{\mathbf w\in\Delta_d}\mathbf w^\top\boldsymbol\ell
 =\max_{\boldsymbol\ell\in\mathcal E}\min_c\ell_c.
\]
Continuity and compactness give attainment.

For attainability, let $\mathbf w$ minimize \eqref{eq:precision-floor}
and let $\mathbf e_c$ be the $c$th coordinate vector. The state
$\mathbf n=m\mathbf e_c$ has probability $\mu_c^m>0$ and permits
selected counts $\mathbf e_c$. Choose
\[
 0<\varepsilon\le\min_{c:w_c>0}\frac{\mu_c^m}{w_c},
 \qquad
 \psi_{m\mathbf e_c,\mathbf e_c}
       =\frac{\varepsilon w_c}{\mu_c^m},
\]
and assign all remaining probability to the empty selection.
These are feasible decision probabilities with
$\mathsf A=\varepsilon$ and $\mathbf d_{\rm F}=\varepsilon\mathbf w$.
Consequently, their FDR constraints satisfy
\[
 \FDR_{\boldsymbol\ell}
 =\varepsilon\mathbf w^\top\boldsymbol\ell
 \le\varepsilon\tau(\mathcal E)
 =\mathsf A\,\tau(\mathcal E)
 \quad(\boldsymbol\ell\in\mathcal E).
\]
Thus the pFDR constraints admit positive activity at the threshold.
The probabilities above certify feasibility; they need not maximize
yield in the pFDR LP.

For separate protection, the upper corner
$\bar{\boldsymbol\ell}$ maximizes every nonnegative weighted
sum over the rectangle. Minimizing
$\mathbf w^\top\bar{\boldsymbol\ell}$ over $\Delta_d$ gives
$\min_c\bar\ell_c$.
\end{proof}

Convexity is needed for the max--min representation, but not for
the lower bound or the attaining construction. For a compact
nonconvex set, those arguments still give the min--max threshold.
For example, the set consisting of $(0.20,0)$ and $(0,0.20)$
has min--max value $0.10$ but max--min value zero.

The max--min formula identifies the compatible population in which
even the safest cell has the largest non-target probability.
Making selection rarer cannot lower worst-case pFDR below
$\tau(\mathcal E)$: whatever the activity, the normalized average
weights $\mathbf d_{\rm F}/\mathsf A$ remain in $\Delta_d$.
This lower bound does not depend on integrality. For example,
independently canceling some nonempty outputs reduces FDR and
activity by the same factor and leaves pFDR unchanged.
Since FDR equals activity times pFDR,
\[
 \sup_{\boldsymbol\ell\in\mathcal E}\FDR_{\boldsymbol\ell}
 \ge\mathsf A\,\tau(\mathcal E).
\]
When $\tau(\mathcal E)>0$, FDR control at level $\alpha$ requires
$\mathsf A\le\alpha/\tau(\mathcal E)$. Thus FDR can permit rare
selection at levels where pFDR and conditional control permit none.

\section{An Oracle Baseline and the Cost of Separate FDR Protection}
\label{app:oracle-comparison}
\label{sec:activity-frontier}

This appendix concerns optimization under FDR and pFDR constraints,
not the conditional requirement of the main paper. It supplies an
exact benchmark for what weaker error control can achieve. Under
the pooled-rate assumptions below, the optimal robust FDR frontier
coincides with that of an oracle knowing one compatible flat
population. Partial identification is not needed for the frontier
itself; its role is that the attaining rule has the same average
performance under every compatible population.

\subsection{The pooled model and the upper-tail rule}

Let $G$ contain all cells that may contain targets. Assume
$\ell_c=1$ outside $G$ and
\[
 \mu_G=\sum_{c\in G}\mu_c,\qquad
 \sum_{c\in G}\mu_c\ell_c=\pi_G,\qquad
 0<\pi_G<\mu_G<1,
\]
for every compatible population. Here $\mu_G$ is the probability
of belonging to $G$, and $\pi_G$ is the probability of being both
in $G$ and a non-target. The pooled non-target rate
$\ell_G=\pi_G/\mu_G$ is therefore known. Assume also that the compatible
set contains the \emph{flat population}, with $\ell_c=\ell_G$
in every cell of $G$. In that population, no cell in $G$ offers
a smaller non-target probability than another.

Write $M=\sum_{c\in G}N_c\sim\operatorname{Bin}(m,\mu_G)$ and
$a_G=\Prob(M>0)=1-(1-\mu_G)^m$. For activity $a\le a_G$,
consider a rule that selects all $M$ candidates in $G$ or none,
giving priority to larger $M$. For $0<a<a_G$, choose a cutoff
$h\in\{1,\ldots,m\}$ with
$\Prob(M>h)\le a\le\Prob(M\ge h)$ and set
\[
 \zeta=\frac{a-\Prob(M>h)}{\Prob(M=h)},\qquad
 \gamma_a(k)=\ind\{k>h\}+\zeta\ind\{k=h\}.
\]
Here $\gamma_a(k)$ is the probability of selecting all candidates
in $G$ when $M=k$, for $k=0,\ldots,m$, and $\zeta\in[0,1]$
is the probability used at the cutoff. At $a=0$ always return nothing; at $a=a_G$ select whenever $M>0$.
This upper-tail rule attains
\begin{equation}
 H_m(a)=\max_{\substack{0\le\gamma(k)\le1,\ \gamma(0)=0\\
                          \E\gamma(M)\le a}}
                    \E[M\gamma(M)],\qquad 0\le a\le a_G.
 \label{eq:H}
\end{equation}
It spends the activity budget on batches containing the most
candidates from $G$. The next result shows that no observable rule
can improve its worst-case FDR or guaranteed yield at that activity.
\begin{theorem}[Oracle-equivalent error and yield at fixed activity]
\label{thm:activity}
Let $G$ be a fixed collection of cells. Suppose every
$\boldsymbol\ell\in\mathcal E$ satisfies $\ell_c=1$ for
$c\notin G$ and $\sum_{c\in G}\mu_c\ell_c=\pi_G$, where
$0<\pi_G<\mu_G:=\sum_{c\in G}\mu_c<1$.
Assume that $\mathcal E$ contains the flat vector with
$\ell_c=\ell_G:=\pi_G/\mu_G$ for every $c\in G$.
With $a_G$ and $H_m$ defined above, fix an activity $a\in[0,1]$.
Every observable rule with $\mathsf{A}=\Prob(R>0)=a$ satisfies
\begin{align}
 \sup_{\boldsymbol{\ell}\in\mathcal{E}}\FDR_{\boldsymbol{\ell}}
 &\ge g(a):=\ell_G a+(1-\ell_G)(a-a_G)_+,
 \label{eq:activity-risk}\\
 \inf_{\boldsymbol{\ell}\in\mathcal{E}}\Yield_{\boldsymbol{\ell}}
 &\le J(a):=\frac{1-\ell_G}{m}H_m(\min\{a,a_G\}),
 \label{eq:activity-yield}
\end{align}
where $(u)_+=\max\{u,0\}$.

The same rule attains both bounds.
\begin{itemize}[leftmargin=*,label=$\bullet$]
\item If $a\le a_G$, use the upper-tail rule with selection
probability $\gamma_a(M)$.
\item If $a>a_G$, select all candidates in $G$ whenever $M>0$.
When $M=0$, select one background candidate with probability
\[
 \frac{a-a_G}{1-a_G}.
\]
\end{itemize}
Consequently, $g(a)$ is the minimum possible worst-case FDR,
and $J(a)$ is the maximum possible guaranteed yield,
among all observable rules with activity $a$.
These are also the minimum FDR and maximum yield at activity $a$
when the flat population is known. Thus shared protection attains
the same frontier as an oracle that knows that population.
\end{theorem}

The pooled rate $\ell_G$ is obtained by averaging over which
cells of $G$ appear in the batch. For an observed batch, selecting
all candidates in $G$ instead has conditional expected FDP
$\sum_{c\in G}N_c\ell_c/M$ when $M>0$. This quantity can exceed
$\ell_G$ in a non-flat compatible population. Thus the benchmark
does not give the conditional guarantee of the main LP.
For $0<a\le a_G$, its FDR is $\ell_Ga$ and its pFDR is
$\ell_G$. For $a>a_G$, it also selects on some background-only
batches, increasing error without adding true discoveries.
The oracle comparison is with the flat population. An oracle
knowing another compatible population can do better.

\subsection{Consequences for FDR and pFDR}

Let $\mathcal Y^*_{\mathcal E}(\alpha;\boldsymbol\mu)$ denote the
largest guaranteed yield under FDR control at level $\alpha$.
This differs from $\mathcal Y_m^{\rm cond}(\alpha)$ in the main text.
\begin{corollary}[Consequences for FDR and pFDR]
\label{cor:frontiers}
Under the assumptions of \Cref{thm:activity}, the following hold.
\begin{itemize}[leftmargin=*,label=$\bullet$]
\item Under FDR control at level $\alpha$, the largest
guaranteed yield is
\begin{equation}
 \mathcal Y^*_{\mathcal{E}}(\alpha;\boldsymbol{\mu})
 =\frac{1-\ell_G}{m}
  H_m\left(\min\{\alpha/\ell_G,a_G\}\right).
 \label{eq:shared-frontier}
\end{equation}
The upper-tail rule with activity
$\min\{\alpha/\ell_G,a_G\}$ attains this value.

If activity must also be at least $a_0\in[0,1]$, a feasible rule
exists exactly when $g(a_0)\le\alpha$.
Whenever this condition holds, the optimal yield remains
\eqref{eq:shared-frontier}.

\item If $\alpha<\ell_G$, no rule with positive activity controls pFDR
in every compatible population.

\item If $\alpha\ge \ell_G$, selecting all candidates in $G$ controls
pFDR and attains the maximum possible yield
$\mu_G-\pi_G$.
\end{itemize}
\end{corollary}

For example, if $\ell_G=0.10$ and $\alpha=0.05$, the optimal
FDR rule can have activity $0.50$ and pFDR $0.10$ when
$a_G\ge0.50$. No positive-activity rule controls pFDR at $0.05$.
The distinction is classical \citep{StoreyJD2003aos}; optimal FDR
procedures can also return many empty outputs in the known two-group
model \citep{HellerR2021jrssb}. This corollary quantifies the
phenomenon under the stated pooled-rate assumptions.

\subsection{Exact yield loss from separate protection}
\label{sec:rect-cost}

Use the family \eqref{eq:sharp-fiber}, constructed in \Cref{app:fiber},
with $s_i=s$ and $\pi_G=\rho s$. This is the symmetric model
in \eqref{eq:symmetric-model}. Each non-background cell can have
non-target probability $\rho$, but their probabilities sum to $\rho$.
Separate protection instead checks probability $\rho$ in all $L$
cells simultaneously. Let $\mathcal Y_m^*(\alpha)$ and
$\mathcal Y_m^{\rm rect}(\alpha)$ denote the optimal guaranteed yields
under shared and separate FDR constraints, both evaluated over the
original $\mathcal E$.
\begin{corollary}[The cost of separate protection]
\label{cor:rectangle}
In this equal-mass model, the largest guaranteed yield under
separate protection is
\begin{equation}
 \mathcal Y^{\rm rect}_m(\alpha)
 =\frac{1-\rho/L}{m}
  H_m\left(\min\{\alpha/\rho,a_G\}\right).
 \label{eq:rectangle-frontier}
\end{equation}
The upper-tail rule attains this value.
Let $\pi_{\rm tar}=Ls(1-\rho/L)$ be the target proportion and hence the
maximum possible yield. For fixed $L,s,\rho,\alpha$, as $m\to\infty$,
\begin{equation}
 \frac{\mathcal Y^*_m(\alpha)}{\pi_{\rm tar}}
 \longrightarrow\min\{1,L\alpha/\rho\},
 \qquad
 \frac{\mathcal Y^{\rm rect}_m(\alpha)}{\pi_{\rm tar}}
 \longrightarrow\min\{1,\alpha/\rho\}.
 \label{eq:asymptotic-frontiers}
\end{equation}
\end{corollary}

Separate protection loses yield because it allows less activity.
Under shared protection, the upper-tail rule has expected FDP
$\rho/L$ when it acts, so it can use activity up to
$\min\{L\alpha/\rho,a_G\}$. Under separate protection, the same
rule must pass an error check with non-target probability $\rho$
in every cell in $G$. Its allowed activity falls to
$\min\{\alpha/\rho,a_G\}$. More batches receive an empty output,
and fewer targets are found. For $L=2$, $\rho=0.20$, and
$\alpha=0.10$, shared protection approaches the maximum possible
yield as batch size grows, whereas separate protection approaches
half of it. The error criterion here is FDR.
See \Cref{app:rectangle} for the proof.

Shared protection still pays a price for not knowing the mixture.
Take $L=2$ and $\rho=1$. At either endpoint, one cell in $G$
contains only targets and the other only non-targets. An oracle that
knows the endpoint can select every target with no false discoveries.
The observations cannot distinguish the endpoints. The best robust
yield, divided by that oracle yield, tends to $\min\{1,2\alpha\}$.
Uncertainty about the mixture causes this loss even under shared
protection.

\subsection{Proof of Theorem~\ref{thm:activity}}
\label{app:activity}

\begin{proof}
The flat population gives bounds that every robust rule must
satisfy. We then show that the proposed rule attains both bounds
under every compatible mixture.
Let $I=\ind\{R>0\}$, and let $R_G$ and $R_\star$ count selected
candidates in $G$ and outside $G$, respectively.
In the flat population,
\[
 \begin{aligned}
 \FDR_{\rm flat}
 &=\ell_G a+(1-\ell_G)\E[R_\star/(R\vee1)]\\
 &\ge\ell_G a+(1-\ell_G)\Prob(I=1,M=0)\\
 &\ge\ell_G a+(1-\ell_G)(a-a_G)_+=g(a).
 \end{aligned}
\]
The first inequality uses that every nonempty output when $M=0$
contains only background candidates. The second follows from
$\Prob(I=1,M>0)\le a_G$.
Worst-case FDR over $\mathcal E$ is at least this value.

Guaranteed yield is at most the flat-population yield
$(1-\ell_G)\E R_G/m$.
Since $R_G\le MI$, define
$\widetilde\gamma(k)=\Prob(I=1\mid M=k)$ for $k>0$ and
$\widetilde\gamma(0)=0$. Then
\[
 \E[MI]=\E[M\widetilde\gamma(M)],\qquad
 \E\widetilde\gamma(M)
 =\Prob(I=1,M>0)\le\min\{a,a_G\}.
\]
The definition of $H_m$ in \eqref{eq:H} therefore bounds
guaranteed yield by $J(a)$.

To verify that the upper-tail rule maximizes $H_m$, take an
interior budget $b\in(0,a_G)$ and its cutoff $h$.
For every feasible activation function $\gamma$,
$(k-h)(\gamma_b(k)-\gamma(k))\ge0$ at every $k$.
Also, $\E\gamma_b(M)=b\ge\E\gamma(M)$, so
\[
 \E[M(\gamma_b(M)-\gamma(M))]
 \ge h\,\E[\gamma_b(M)-\gamma(M)]\ge0.
\]
The endpoint budgets use $\gamma_0=0$ and
$\gamma_{a_G}=\ind\{M>0\}$.

Now put $b=\min\{a,a_G\}$ and select all candidates in $G$
with probability $\gamma_b(M)$.
For $k>0$, the multinomial count distribution gives
$\E[N_c/k\mid M=k]=\mu_c/\mu_G$ for $c\in G$.
Activation depends only on $M$ and an independent coin, so these
conditional means are unchanged when we also condition on activation,
whenever activation has positive probability. Thus expected FDP
conditional on $M=k$ and activation is
\[
 \sum_{c\in G}\frac{\mu_c}{\mu_G}\ell_c=\ell_G
\]
in every compatible population. Its expected true-discovery count
given $M=k$ and activation is $k(1-\ell_G)$.
Thus FDR is $\ell_G b$ and yield is $(1-\ell_G)H_m(b)/m$.
If $a>a_G$, the rule also selects one background candidate when
$M=0$ with probability $(a-a_G)/(1-a_G)$.
This adds $a-a_G$ to activity and FDR and adds no yield.
The probability is well defined because $a_G<1$ for finite $m$.
Total FDR is then $\ell_G a_G+a-a_G=g(a)$, while yield
remains $J(a)$.

Both bounds use only the flat population, and the same rule
attains them when $\mathcal E$ consists of that population alone.
This proves the stated oracle equivalence.
\end{proof}

\subsection{Proof of Corollary~\ref{cor:frontiers}}
\label{app:frontiers}

\begin{proof}
By \Cref{thm:activity}, every rule satisfying the FDR constraint
has $\ell_G\mathsf A\le\alpha$.
The optimal yield $J(a)$ increases up to $a_G$ and is constant
thereafter. The theorem's rule at activity
$a^*=\min\{\alpha/\ell_G,a_G\}$ is feasible and attains
\eqref{eq:shared-frontier}.

For a required activity $a_0$, monotonicity of $g$ makes
$g(a_0)\le\alpha$ necessary.
If it holds and $a_0\le a^*$, the same optimizer is feasible.
If $a_0>a^*$, feasibility forces $a^*=a_G$; otherwise
$\ell_Ga_0>\alpha$.
The rule at activity $a_0$ then has FDR $g(a_0)$ and the same
maximal yield. This proves sufficiency and shows that a feasible
activity requirement does not reduce the optimal yield.

For pFDR, the flat population gives a lower bound $\ell_G$
for every positive-activity rule. Selecting all candidates in
$G$ attains pFDR $\ell_G$ and selects every target, giving
yield $\mu_G-\pi_G$.
\end{proof}

\subsection{Proof of Corollary~\ref{cor:rectangle}}
\label{app:rectangle}

\begin{proof}
In the equal-mass model, the rectangle contains the vector with
non-target probability $\rho$ in every cell of $G$ and one
in the background cell. At this vector, every nonempty output
has conditional expected FDP at least $\rho$.
Thus any rule satisfying the separate FDR constraint has activity
at most $\alpha/\rho$.
Combining this activity bound with the yield bound in
\Cref{thm:activity} gives \eqref{eq:rectangle-frontier}.
The upper-tail rule with
$b=\min\{\alpha/\rho,a_G\}$ attains the bound: its rectangular
FDR is $\rho b$, and its yield in every original compatible
population is $(1-\rho/L)H_m(b)/m$.

For the large-batch limits, any activation function with
$\E\gamma(M)=b$ satisfies
\[
 \left|\E[(M/m)\gamma(M)]-\mu_G b\right|
 \le\E|M/m-\mu_G|
 \le\sqrt{\mu_G(1-\mu_G)/m}.
\]
The optimizer defining $H_m(b)$ uses its full budget, so this
bound applies to the optimal shared and separate rules.
Their budgets in \eqref{eq:shared-frontier} and
\eqref{eq:rectangle-frontier} tend to
$\min\{1,L\alpha/\rho\}$ and $\min\{1,\alpha/\rho\}$,
respectively, because $a_G\to1$.
Dividing the corresponding yields by
$\pi_{\rm tar}=\mu_G(1-\rho/L)$ proves
\eqref{eq:asymptotic-frontiers}.

For the endpoint-oracle comparison above, $L=2$
and $\rho=1$ give one pure-target cell of mass
$s=\pi_{\rm tar}$ at either endpoint. An oracle selecting
that cell has zero FDR and yield $s$, giving the stated ratio.
\end{proof}

\section{Numerical Comparisons under FDR and pFDR Control}
\label{app:fdr-numerics}

The following comparisons use the populations and batch size from
\Cref{sec:evidence}, with the FDR and pFDR programs defined in
\Cref{app:average-criteria}. They quantify the yield cost of the
conditional guarantee and illustrate how FDR control can permit
infrequent selections with much larger error among nonempty outputs.

For the three-cell segment in \Cref{sec:conditional-example},
at level $0.35$ the pFDR LP has activity $0.9913$ and guaranteed
yield $0.2659$, compared with activity $0.8980$ and yield $0.2014$
for the conditional LP. The higher yield measures a cost of requiring
the bound for each output. The pFDR optimizer necessarily uses
some selections whose conditional expected FDP exceeds $0.35$
in a compatible population. Otherwise it would be feasible for the
conditional LP and could not exceed its optimal yield. Its error
remains controlled only after averaging over nonempty outputs.

\begin{figure}[tbp]
\centering
\includegraphics[width=\linewidth]{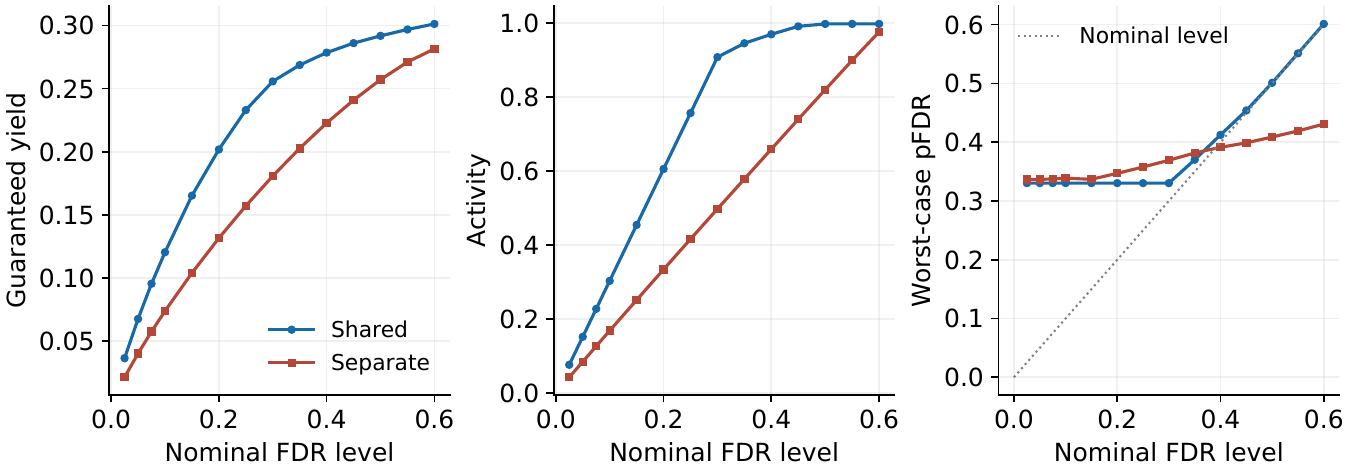}
\caption{Rules maximizing guaranteed yield under FDR control in the
three-cell example, with batch size 12. For both methods, reported
FDR and pFDR are worst-case values over the original set $\mathcal E$,
and yield is its minimum over that set. Separate protection imposes
its error constraint over the larger rectangle. The dotted line in
the right panel marks the nominal FDR level; it is not a pFDR
guarantee. These FDR-optimized benchmarks need not satisfy the
conditional expected-FDP requirement of the main procedure.}
\label{fig:population-lp}
\end{figure}

At level $0.10$, which is below both pFDR thresholds, positive-activity
pFDR and conditional control are impossible. FDR control can still
permit rare selections because empty outputs contribute zero.
The shared FDR LP gives guaranteed yield $0.1204$,
activity $0.3027$, and worst-case pFDR $0.3304$. Separate protection
gives yield $0.0738$, activity $0.1681$, and worst-case pFDR $0.3387$.
The shared worst-case FDR is $0.1000$. The separate rule's FDR,
evaluated over the original compatible set, is $0.0569$, because
its constraint protects against the larger rectangle. Both worst-case pFDR values exceed $0.10$, so neither rule
satisfies pFDR or conditional error control at this level.
\Cref{fig:population-lp} gives the comparison over a range of FDR levels.

For the segment in \Cref{sec:evidence} whose second endpoint attains
all cell maxima, direct FDR LP calculations confirm equality between
shared and separate protection. At levels $0.10$, $0.20$, and $0.35$,
both give guaranteed yields $0.143746$, $0.248050$, and $0.338007$.
For the numerical comparisons reported here,
the largest primal constraint residual was below $9\times10^{-11}$
and the largest primal--dual objective gap below $5\times10^{-15}$.
In the symmetric model, LP values agree with
\Cref{thm:activity,cor:rectangle} to within $10^{-7}$.
These floating-point checks supplement the analytic calculations;
they are not formal numerical certificates.

\end{document}